\documentclass[onecolumn,secnumarabic,amssymb, nobibnotes, aps, prb]{revtex4-2}
\usepackage{graphicx}
\usepackage{epstopdf}
\usepackage{caption}
\usepackage{subcaption}
\usepackage{xcolor}

\newcommand{\bey}{\begin{eqnarray}}
\newcommand{\eey}{\end{eqnarray}}
\newcommand{\vep}{\varepsilon}

\newcommand{\env}[1]{\texttt{#1}}
\usepackage{booktabs}
\usepackage{tabularx}
\usepackage{threeparttable}
\usepackage{multirow}
\usepackage[margin=25mm]{geometry}
\usepackage{amsmath,amssymb,bm}
\usepackage{booktabs}
\usepackage{siunitx}
\usepackage{enumitem}
\usepackage[T1]{fontenc}
\usepackage{lmodern}
\usepackage{microtype}

\begin{document}

\title{Ge-I to Ge-II phase transition under large plastic deformation at high pressures : an in situ study}

\author{Vaishnavi Sharma}
\affiliation{High Pressure \& Synchrotron Radiation Physics Division, Bhabha Atomic Research Centre, Trombay, Mumbai 400 085, India}
\affiliation{Homi Bhabha National Institute, Anushaktinagar,  Mumbai 400 094, India}
\author{K. K. Pandey}
\email[Corresponding author: ]{kkpandey@barc.gov.in}
\affiliation{High Pressure \& Synchrotron Radiation Physics Division, Bhabha Atomic Research Centre, Trombay, Mumbai 400 085, India}
\affiliation{Homi Bhabha National Institute, Anushaktinagar,  Mumbai 400 094, India}
\author{Rahul Kaiwart}
\affiliation{High Pressure \& Synchrotron Radiation Physics Division, Bhabha Atomic Research Centre, Trombay, Mumbai 400 085, India}
\affiliation{Homi Bhabha National Institute, Anushaktinagar,  Mumbai 400 094, India}
\author{H. K. Poswal}
\affiliation{High Pressure \& Synchrotron Radiation Physics Division, Bhabha Atomic Research Centre, Trombay, Mumbai 400 085, India}
\affiliation{Homi Bhabha National Institute, Anushaktinagar,  Mumbai 400 094, India}
\author{Valery I. Levitas}
\affiliation{Department of Aerospace Engineering, Iowa State University, Ames, Iowa 50011, USA}
\affiliation{Department of Mechanical Engineering, Iowa State University, Ames, Iowa 50011, USA}

\date{\today}
\begin{abstract}
High-pressure large plastic deformation (HP-LPD) may drastically affect phase transition (PT) pressure, sequence, kinetics and pathways. These alterations are often explained in terms of stress concentrator hypothesis, phase field or LAMMPS simulations, though in situ experimental studies are quite rare. Here we present a comparative in situ study on the diamond (Ge-I) to $\beta-Sn$ (Ge-II) PT in germanium (Ge) under hydrostatic high-pressure (HHP) and HP-LPD conditions using multiple techniques, viz. X-ray diffraction, Raman spectroscopy and extended X-ray absorption  fine structure  measurements.  HP-LPD in Ge was achieved using rotational diamond anvil cell (RDAC) whereas HHP studies were performed using conventional DAC. Our study shows nearly three times reduction in Ge-I to Ge-II PT initiation pressure in case of HP-LPD, though pressure in individual phases at PT initiation is quite different, i. e. $\sim$ 3.1 GPa  in Ge-I and ~ 10.3 GPa in the Ge-II phase. Deviatoric stress and modified Williamson-Hall analysis for coherent domain size and dislocation density estimation  using XRD measurements confirms achievement of SPD in RDAC below PT initiation pressure. The PT initiation pressure is nearly similar at different radial positions in RDAC. The phase fraction of Ge-II phase increases with further plastic deformation at same load conditions, suggesting primary role of the accumulated plastic strain for this PT,  and hence applicability of accumulated plastic-strain induced kinetics to this PT. Texture and orientation relationship (OR) analysis between Ge-I and Ge-II phases suggest $\Sigma3$-twin-accommodated Bain reference OR, defined as a $60^\circ$ rotation about a parent $\langle111\rangle_{\rm cd}$ axis applied to the primary Bain correspondence. Raman measurements which is more sensitive to local stresses  show significant splitting in the  triply degenerate $T_{2g}$ mode  and suggest a much higher saturated mean deviatoric stresses at grain lavel, $\sim$ 10 GPa at macro pressures as low as 2 GPa. Consistent with Raman studies, XAS studies also exhibit significant increase in $\sigma^2$ values of Ge-Ge bond distance distribution, from $\sim$ 0.0036 to $\sim$ 0.013, which is much higher than usual temperature debye waller factor ($\sim$ 0.0028). This huge increase cannot be attributed to merely static positional disorder due to the mean deviatoric stress estimates from XRD, unless we invoke sizable contribution from large localized strain at dislocation core, defects and dislocation pile up. The PT completion pressure is nearly similar for both the cases, $\sim$ 12.7 GPa for HHP and  $\sim$13.6 GPa for HP-LPD case. These study provide the first in situ quantitative estimates of stress concentrators and their important role in the plastic strain driven PT in Ge.  
\end{abstract}

\maketitle

\section{Introduction}

Several theoretical and experimental investigations \cite{Blank1994, Levitas2002,LevitasPRB2004,Levitas2004,Ma2006, Levitas2012,Ji2012,Javanbakht2016,PandeyActa2020, Levitas-etal-NatCom-23,DharNPJ2024} have consistently shown that high-pressure large plastic deformation (HP-LPD) markedly lowers the phase transition (PT) initiation pressures; reduces PT hysteresis \cite{Javanbakht2016}; alters PT sequence; facilitates synthesis of novel phases that are otherwise inaccessible under purely hydrostatic conditions \cite{Blank1994,Levitas2012}, converts reversible transitions into irreversible ones, etc. HP-LPD invariably involves shear stresses, though these alone need not provide sufficient driving force for the PT as shear strength of most of the materials are of the order of a few GPa only. During HP-LPD, accumulated plastic strain acts like a time like parameter and controls PT kinetics \cite{Levitas2002}.  To explain these phenomena, it has been hypothesized and shown through LAMMPS and phase field simulations \cite{Levitas-ProgMatSci-26} that plastic straining at high pressures gives rise to stress concentrators with dislocation pile up at grain boundaries, sometimes even more than 100, which act as new nucleation sites for the PT at much lower macro-pressures than the corresponding PT pressure under hydrostatic high-pressure (HHP) conditions. For example, $\alpha\to\omega$ PT initiation  pressures reduces from 6 GPa to $\sim$ 1.2 GPa for   ultra-pure Zr \cite{PandeyActa2020} under HP-LPD, from $\sim$ 8.1-13 GPa  to 6.7 GPa for hexagonal boron nitride to wurtzite boron nitride \cite{Ji2012}, from $\sim$ 15 GPa to  10.8 GPa for $\alpha\to\varepsilon$ PT in iron \cite{Ma2006}.

\begin{figure}[h!]
\includegraphics[width=0.6\linewidth]{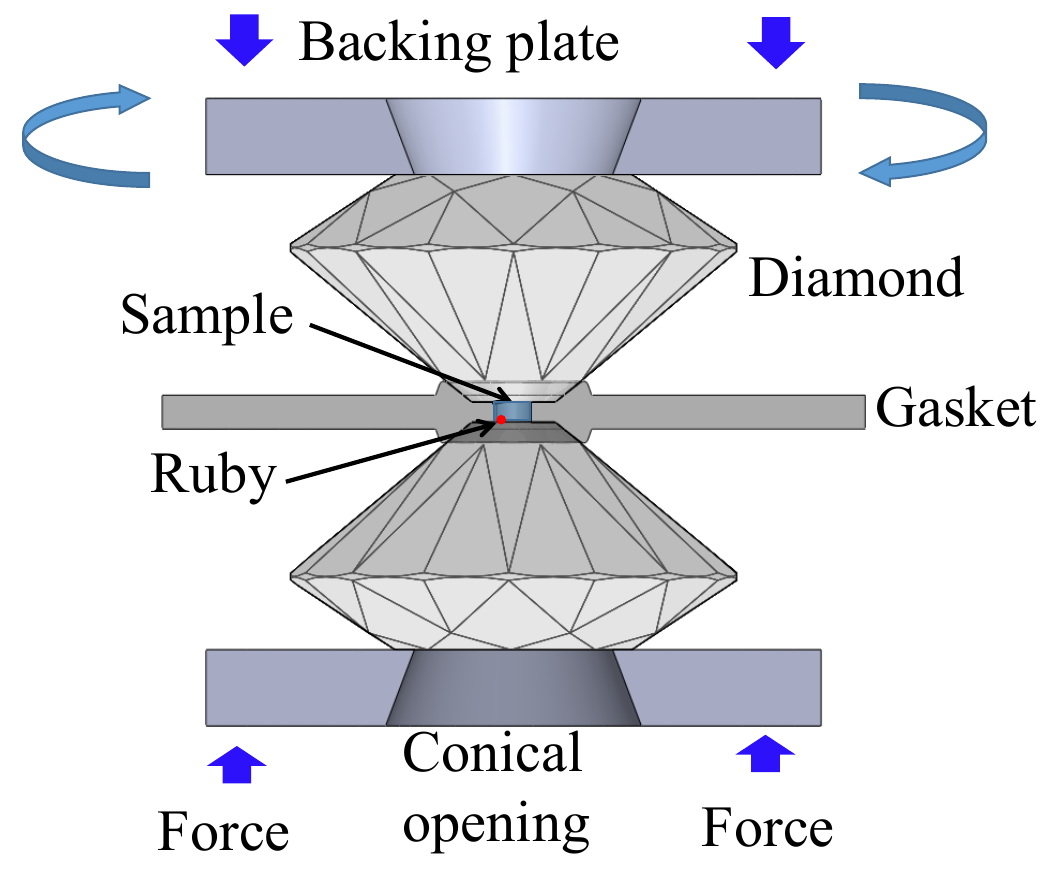}
\caption{Schematics of rotational diamond anvil cell \cite{Pandey2024RDAC}.}
\label{fig:rdacschematic}
\end{figure}

Though the conjecture of stress concentrators has become well established, there are hardly any in situ experiment study validating this hypothesis to the best of our knowledge. Ex situ studies are of little help as these high localized stress regions relax at ambient conditions. In this regard, rotational diamond anvil cells (RDACs) with the introduction of plastic shear via anvil rotation (see fig. \ref{fig:rdacschematic}) and transparent anvils in X-rays as well as optical region, has become a powerful tool for in situ investigations and has demonstrated profound effects on both the thermodynamics and kinetics of phase transformations \cite{Pandey2024RDAC}. RDAC generates substantial plastic strain while maintaining high-pressure conditions. This capability enables systematic examination of the relationship between shear strain, phase transformation behavior, and microstructural evolution. In particular, crystallographic texture analysis offers valuable insight into transformation mechanisms because preferred orientation development reflects the influence of stress state, variant selection, and orientation inheritance between parent and product phases.

To validate the hypothesis and study the micro-structural evolution during HP-LPD, we have chosen germanium (Ge), a well studied semiconductor material under pressure \cite{Bundy1963,Jamieson1963,Kasper1964,Bates1965, Qadri1983, Olijnyk1984, Vohra1986, Nelmes1996, Takemura2000}, as an example. Like silicon (Si), Ge is also a technologically important group-IV semiconductor whose structural and electronic properties are highly sensitive to pressure. Ge exhibits nearly similar high-pressure behavior of silicon (Si), with ambient cubic diamond (Ge-I) phase to metallic $\beta-Sn$ (Ge-II) PT at $\sim$ 11 to 12 GPa, however PT pressure to other phases viz. IV (orthorhombic $Imma$) \cite{Nelmes1996}, V (hexagonal $P6/mmm$), VI (orthorhombic $Cmca$)  and VII (hcp $P6_3/mmc$) ranges from 75 GPa to 180 GPa \cite{Takemura2000}, unlike Si which exhibit PT to these phases at relatively much lower pressures below 50 GPa \cite{Olijnyk1984}. 
Recent studies also exhibit metastable phases, such as semiconducting allotrope ST12 structure (a simple tetragonal structure with space group $P4_32_2$) \cite{Zhao2017}. 
These high-pressure phases of Ge have attracted considerable interest because of their potential applications in optoelectronics, superconductivity, and phase-change technologies. 
In particular, hexagonal Ge has demonstrated direct-bandgap emission, making it promising for optoelectronic applications \cite{Fadaly2020}. Furthermore, pressure-induced superconductivity has recently been reported in a novel orthorhombic oP32 Ge allotrope \cite{Deng2024}. Separately, Ge-containing chalcogenide alloys, particularly Ge-Sb-Te (GST), are widely investigated for non-volatile phase-change memories and reconfigurable photonic devices \cite{Guo2019}. 

Although pressure is the primary driving force for the PT's, recent studies suggest that non-hydrostatic stresses significantly influence the transformation process in these semiconductors\cite{Bradby2002,Oliver2009}. Indentation experiments performed using sharp diamond tips have demonstrated the formation of $\beta-Sn$  Ge under localized loading conditions where substantial shear stresses are generated \cite{Gerk1978, Jang2005}. In contrast, experiments employing spherical indenter, which produce comparatively lower shear stresses, often fail to induce the transformation under similar loading conditions. Recent in situ studies have shown that plastic shear can significantly influence phase transformation (PT) behavior in silicon \cite{LevitasPRB2012,Yesudhas2024}. The onset pressure for the Si-I $\to$ Si-II transformation is drastically reduced from 16.2 GPa under hydrostatic conditions to just 0.3 GPa under plastic deformation, and that phases such as Si-III and Si-XI, normally inaccessible, can be stabilized through shear \cite{Yesudhas2024}.

The behavior of Ge and Si during decompression is even more complex. The $\beta-Sn$ phase does not revert back to the cubic-diamond structure upon pressure release. Instead, it may transform to rhombohedral (R8) structure or the body-centered cubic BC8 phase, depending on pressure release rate. The BC8 phase may subsequently evolves into the hexagonal diamond structure over time at ambient conditions. However, even modest deviations from hydrostatic conditions can dramatically alter the transformation sequence. Under non-hydrostatic conditions, $\beta-Sn$ Ge preferentially transforms into the metastable ST12 phase rather than following the R8 $\to$ BC8 pathway. Earlier investigations have shown that the formation of ST12 can occur even when only a small portion of the sample experiences direct contact with both diamond anvils \cite{Haberl2014}. The influence of shear deformation on phase stability has been further emphasized by high-pressure torsion (HPT) experiments \cite{Ikoma2025}, where ST12 Ge has been synthesized at pressures significantly lower than those typically required in conventional hydrostatic compression experiments.

Despite several evidences of importance of shear and plastic deformation, its quantitative role in governing PT in Ge is relatively less explored or limited to observation. In the present work, we have used multiple in situ techniques viz. X-ray diffraction (XRD), Raman spectroscopy and extended X-ray absorption fine structure (EXAFS) measurements in RDAC, which provide structural insights in  a broad length scale, ranging from mesoscopic  (texture, dislocation density, domain size) to atomic level local coordination. With micro-focused X-ray beam at synchrotron and confocal micro-Raman spectroscopy, we could also perform spatially resolved studies to map heterogeneities within culet diameter of RDAC anvils. The results have been compared with our HHP studies on same Ge sample. We have primarily focused our investigations to the Ge-I to Ge-II PT to establish correlation among plastic strain, microstructure and phase fraction of Ge-II. 

\section{Experimental details}

High-pressure experiments were carried out under both HHP and HP-LPD conditions. For HHP experiments, a conventional Mao-Bell type diamond anvil cell (DAC) was used. Sample chamber was prepared by drilling a hole of $\sim$ 200 $\mu m$ in a tungsten gasket, pre-indented from 250 $\mu m$  to $\sim$ 50 $\mu m$ . For these studies powdered Ge sample was prepared by crushing and grinding single crystal of ultra pure Ge in agate mortar and pestle for about 45 minutes until it reached a nearly uniform powdered state. For HHP studies, silicone oil was used as the pressure-transmitting medium (PTM) to maintain quasi-hydrostatic conditions. For HP-LPD studies plastic powdered Ge sample was loaded in a pre-indented copper gasket in RDAC without any PTM. Using soft metal such as copper as gasket material enables the generation of significant shear stresses and plastic deformation in sample through controlled anvil rotation. All the XRD and EXAFS measurements were carried out at the Extreme Conditions X-ray Diffraction (ECXRD) beamline, BL-11, at the Indus-2 synchrotron facility, India \cite{Pandey2013,Poswal2024} and diffraction images were recorded at MAR345 imaging plate detector.

\subsection{X-ray diffraction measurements}
For HHP XRD measurements, the powdered Ge sample was loaded in the sample chamber along with gold (Au) as pressure marker and well known equation of state of Au \cite{Dewaele2004} was used to estimate pressure in sample. Monochromatic X-rays of wavelength 0.4965 $\AA$ and 0.5023 $\AA$, micro-focused to $\sim$ 30 $\mu m$ x 30 $\mu m$, were used for  the HHP and HP-LPD experiments, respectively. For HHP experiments pressure was raised in small steps of $\sim$ 0.3 GPa, whereas for HP-LPD experiments, RDAC was loaded to several load and rotation conditions until we observed Ge-I to Ge-II PT completion and XRD data was recorded at each  condition. The culet diameter of the anvils used in RDAC was approximately 400  $\mu m$. To capture the spatial heterogeneities  in pressure, phase fraction etc. across the sample, 2D XRD images were recorded through a series of scans along the sample diameter, with a step size of 20 $\mu m$. The XRD images were converted to 1D diffraction pattern using FIT2D \cite{Hammersley2016} and Dioptas software \cite{Prescher2015} and subsequently analyzed using GSAS II \cite{Toby2013}  and MAUD software \cite{Lutterotti1999, Lutterotti2010}. Deviatoric stress at different loading conditions at culet center was estimated using Singh's method for axial geometry using pressure dependent single crsytal elastic constants. Dislocation density and coherent crystalline domain size was estimated using modified Williamson-Hall method incorporating dislocation contrast factor. 
\subsection{micro Raman measurements}
For HHP Raman studies, ruby particles were used as pressure calibrant and pressure in sample was estimated using well established shift in R1 ruby-fluorescence peak \cite{Mao1986}. Similar to XRD measurements, sample was loaded in a pre-indented tungsten gasket and silicone oil was used as PTM. For HP-LPD studies, again powdered Ge was loaded in copper gasket without any PTM and sample was subjected to nearly same loading conditions as in XRD measurements and scanning Raman data was recorded at these conditions across anvil culet in steps of 20 $\mu m$. All Raman measurements were carried out at a customized dispersive confocal micro-Raman system configured around Shemrock 500i spectrograph equipped with Peltier cooled Andor CCD camera. A 532 nm SLM-DPSS CW laser was used as excitation source.   
\subsection {Extended X-ray absorption fine structure measurements}
One of the limitations of recording high-pressure EXAFS data is the glitches arising due to diffraction from single crystal diamond anvils. One can overcome this issue by either using nano-sintered diamond anvils or recording several EXAFS data with different orientation of DAC with respect to incident X-ray beam. By changing the orientation, glitches due to anvil shifts whereas EXAFS pattern remains same, provided sample is well centered at the intersection point of incident X-ray beam and the rotation axis of sample stage. We used the second method with carefully aligning the sample withing ~ 20 $\mu m$ to the intersection point. EXAFS measurements were carried out at same ECXRD beamline (BL-11) at Indus-2 using ionization chambers filled with Ar gas for recording $I_o$ and $I$ at different X-ray energies. The X-ray energy was scanned across Ge K-edge (11108 eV) in a continuous-energy-scan mode \cite{Frahm1988, Poswal2015} as described in our earlier reports \cite{ Poswal2024, Kaiwart2023} in steps of seven different angles from $-3^\circ$ to $+3^\circ$ and glitches were removed using Hong et al. method \cite{Hong2009}. The EXAFS data was recorded at different load-rotation conditions across the Ge-I $\to$ Ge-II PT. The data was processed and analyzed using Artemis software \cite{Ravel2005} as implemented in Demeter package.   
\subsection {Thickness estimation}
Accumulated plastic strain, $q$, in the sample has been estimated as $ln(h_o/h)$  where $h_o$ and $h$ are initial and final thickness of sample at a given load condition in RDAC. This is a valid analytical expression, at least at the culet center where shear stresses are zero under axis symmetric approximation in RDAC. To get sample thickness at different loading conditions  we carried out X-ray absorption scan and used Beer-Lambert exponential attenuation law, $I=I_oe^{-\rho(\mu /\rho_o)t}$, where $I_o$ and $I$ are X-ray beam intensity before and after sample, and $\rho$, $\mu/\rho_o$ and $t$ are density at high pressures, mass attenuation coefficient at ambient condition and sample thickness, respectively. 

\section{Results and discussion}
\subsection{X-ray diffraction measurements}
\subsubsection{Hydrostatic high-pressure studies}
\begin{figure}[htbp]
    \centering
    
    \begin{subfigure}[b]{0.48\textwidth}
        \centering
        \includegraphics[width=\textwidth]{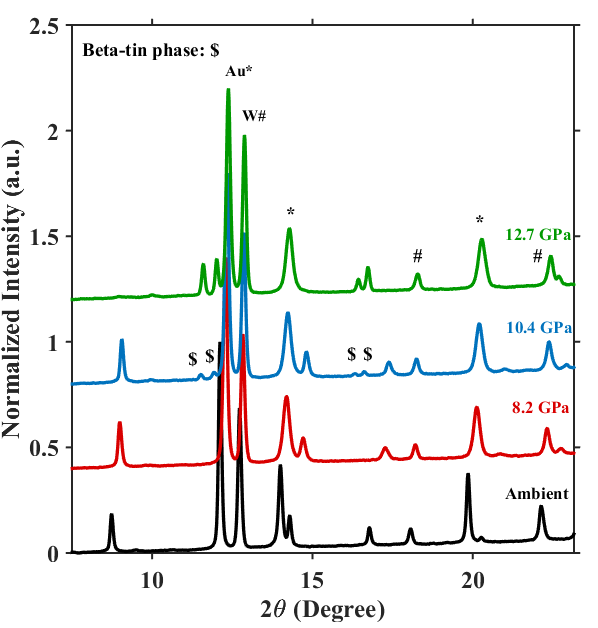}
        \caption{Stacked XRD patterns under hydrostatic high-pressure  conditions}
        \label{fig:xrdHHP}
    \end{subfigure}
    \begin{subfigure}[b]{0.48\textwidth}
        \centering
        \includegraphics[width=\textwidth]{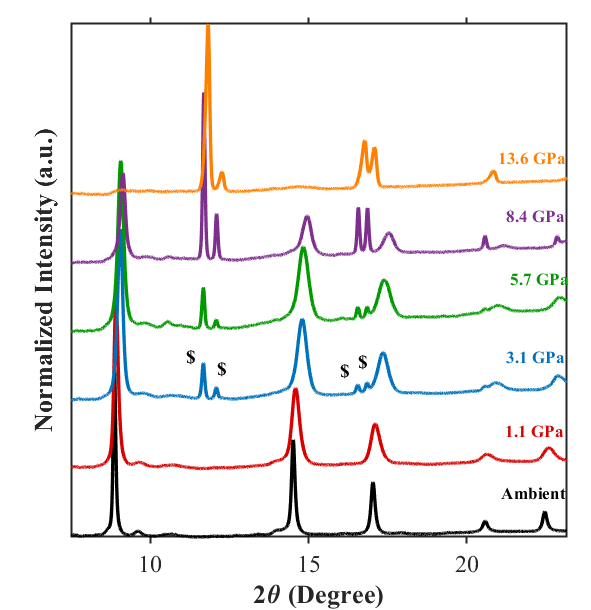}
        \caption{Stacked XRD patterns under  high-pressure large plastic deformation conditions}
        \label{fig:xrdHPSPD}
    \end{subfigure}
    \caption{Stacked XRD patterns of germanium at a few presentative pressures. Peaks designated as $\$$ correspond to Ge-II ($\beta-Sn$) phase.}
    \label{fig:main}
\end{figure}

\begin{figure}[h!]
\includegraphics[width=0.8\linewidth]{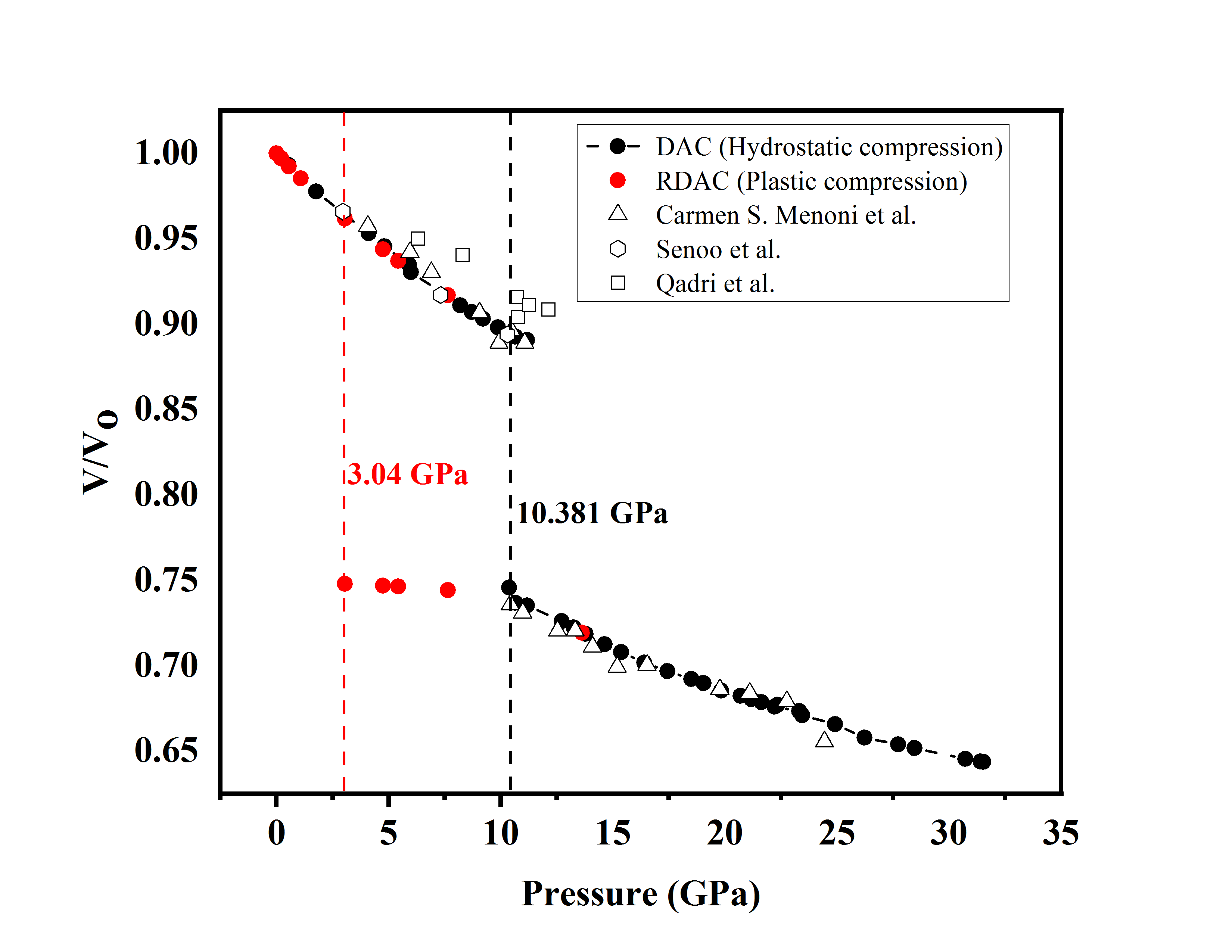}
\caption{Pressure-volume evolution of Ge-I and Ge-II phases during hydrostatic compression and plastic compression. For comparision, P-V data by Menoni et al. \cite{Menoni1986}, Senoo et al. \cite {Senoo1975} and Qadri et al. \cite{Qadri1983} are also shown in the plot.} 
\label{fig:EOS}
\end{figure}

In our HHP studies,  first signature of Ge-I $\to$ Ge-II PT was observed at $\sim$ 10.4 GPa (Fig. \ref{fig:xrdHHP}). The PT completed at $\sim$ 12.7 GPa. Beside the Ge-I $\to$ Ge-II PT, no other phases were discernible in our measurements. The pressure-volume behaviour under quasi hydrostatic conditions (Fig. \ref{fig:EOS}) with a volume drop of nearly 18\% is quite consistent with earlier reports \cite{Menoni1986, Queisser1991}. The bulk modulus and its pressure derivative, obtained by fitting  third order Birch-Murnaghan equation to the pressure-volume data using EOSFIT-GUI software \cite{GonzalezPlatas2016}, is compared with earlier reported values in Table \ref{table:EOS}. 
\begin{table}[h!]
\centering
\caption{Experimental and theoretical estimates of the
ambient pressure bulk modulus ($B_0$) and its pressure derivative
($B'_0$) for diamond-cubic (Ge-I) and $\beta-Sn$ (Ge-II)
phases of germanium.}
\label{table:EOS}
\begin{tabularx}{0.8\textwidth}{lclclclcl}
\hline
\hline
Phase &  Method & $B_0$ (GPa) & $B'_0$ \\
\hline
\multirow{7}{*}{Ge-I}
&\bf{Exp. (This work)} & 76.6(3.2) & 3.4 (0.6) \\
&Exp. \cite{McSkimin1963} & 75.0 & 4.55 \\
&Exp. \cite{Menoni1986} & 74.9 & 3.0 \\
&Exp. \cite{Queisser1991} & 64.7 & 5.0 \\
&Exp. \cite{DiCicco2003} & $77(4)$ & $4.3(1.0)$ \\
&First-principles \cite{Chang1986} & 71--78 & 3.7--3.9 \\
&Exp. \cite{Yan2015} & $87.8(3.1)$ & $5.9(1.2)$ \\
\hline
\multirow{6}{*}{Ge-II}
&\bf{Exp. (This work)} & 82.3(3.2) & 4.4 (0.3) \\
&  Exp.\cite{Menoni1986}& $90(10)$ & $4(1)$ \\

&  Exp. \cite{Queisser1991} & 57.7 & 5.3 \\

&  Exp. \cite{DiCicco2003} & $129(5)$ & $7(2)$ \\

&   First-principles \cite{Chang1986} & 90 & 3.7 \\

&  Exp. \cite{Yan2015} & $95.8(12.3)$ & $2.5(0.7)$ \\
\hline
\hline
\end{tabularx}

\label{table:EOS}
\end{table}

\subsubsection{Rotational diamond anvil studies}
\begin{figure}[htbp]
    \centering
    
    \begin{subfigure}[b]{0.48\textwidth}
        \centering
        \includegraphics[width=\textwidth]{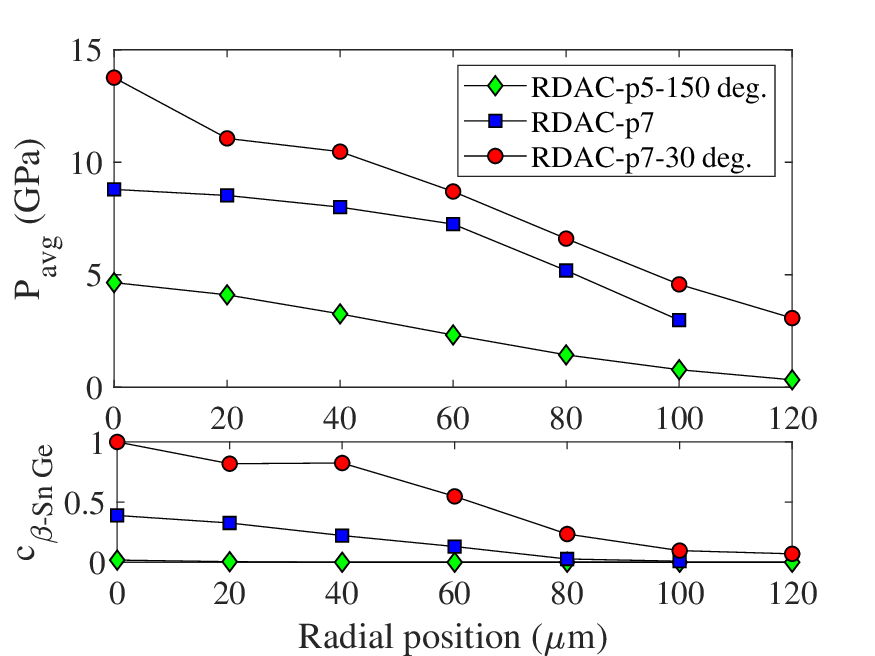}
        \caption{}
        \label{fig:radialprofile}
    \end{subfigure}
    \begin{subfigure}[b]{0.48\textwidth}
        \centering
        \includegraphics[width=\textwidth]{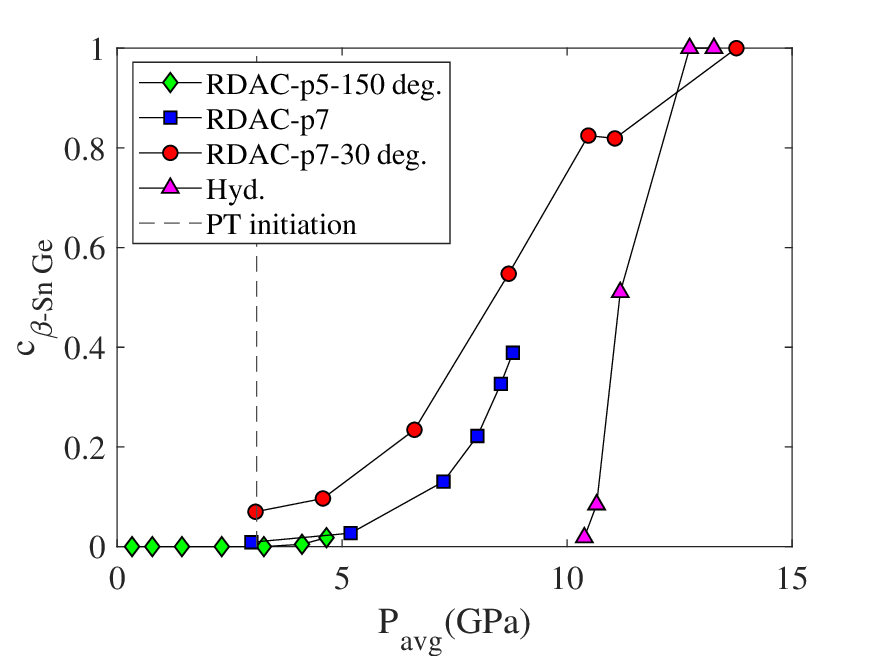}
        \caption{}
        \label{fig:phasefracwithpressure}
    \end{subfigure}
    \caption{(a) Radial profiles of average pressure in Ge-I and Ge-II phases and phase fraction, $c$ of Ge-II ($\beta-Sn$) phase at different representative load-shear conditions; (b) Evolution of phase fraction, $c$ of Ge-II ($\beta-Sn$) phase as a function of pressure under HHP and HP-LPD conditions.  }
    \label{fig:main}
\end{figure}

To achieve HP-LPD in Ge, the sample loaded in copper gasket in the RDAC was subjected to several load and shear conditions, designated as P0 to P7. Our earlier studies have shown that with compression a conical pressure profile builds up in RDAC with maximum pressure at center of anvil culet. The signature of PT also first appears at the center of culet \cite{PandeyActa2020,Yesudhas2024}. So, initially only compression was applied and XRD data was collected at the center of RDAC culet till we observe any signature of PT.  We observed first signature of the Ge-II phase at pressures as low as 3.1 GPa at P4 loading condition (Fig. \ref{fig:xrdHPSPD}) which is nearly 3 times lower that that under HHP conditions. The sample was further compressed to $\sim$ 4.7 GPa at culet center at P5 loading condition. The phase fraction of G-II increased to $\sim$ 5\%.  At this load condition sample was subjected to several RDAC rotation steps, viz. $30^\circ$, $90^\circ$ and $150^\circ$ and XRD data was recorded not only at the culet center, but across entire culet in steps of 20 $\mu m$. However, phase fraction of Ge-II marginally improved to 8\% only. This implies that beside plastic strain, pressure also plays important role in the Ge-I to Ge-II transition. Subsequently the sample was again subjected further higher compression (P6 and P7) which resulted as $\sim$ 8.4 GPa pressure at center and phase fraction of Ge-II increased to $\sim$ 40\%. At this load condition (P7) again XRD data was collected in steps of 20 $\mu m$ across entire culet. We observed phase fraction variation from $\sim$ 1\% at radial position where pressure was $\sim$ 3 GPa, to 40 \% at culet center. At this loading condition (P7) we applied RDAC torsion of $30^\circ$ which resulted in a steep increase in pressure at culet center to $\sim$ 13.6 GPa and complete transformation to Ge-II phase at center. Again scanning XRD data was recorded across culet anvil. Now signature of Ge-II was present at all radial positions, with pressure and phase fraction at culet edge as $\sim$ 3 GPa and 1\%, respectively. Radially averaged pressure and Ge-II phase fraction profiles at different load and shear conditions are shown in Fig. \ref{fig:radialprofile}.  We observed nearly similar PT initiation pressure ($\sim$ 3GPa) at different radial positions, irrespective of load and shear stress conditions which is quite different at culet center and edge. The behavior is similar to our earlier investigations on Zr and Si \cite{PandeyActa2020,Yesudhas2024}.  

Ge-II phase fraction evolution with pressure in HHP and HP-LPD conditions are compared in Fig.\ref{fig:phasefracwithpressure}. Even though PT initiation pressure is much lower in case of HP-LPD than that under HHP, the PT completion pressure is nearly similar, $\sim$ 12.7 GPa for HHP and  $\sim$13.6 GPa for HP-LPD case. Slightly higher pressure in HP-LPD case as might be due to larger concentration of defects/ dislocation density acting as obstacles in the growth process. To examine whether state of plastic deformation was achieved or not before PT, the XRD data was analyzed to extract deviatoric stresses at different loading and shear conditions using A. K. Singh's method for axial XRD measurements \cite{Singh1993,SinghEtAl1998, Duffy2005}. As this method is applicable only at the symmetry axis at culet center, we used XRD data at culet center only for this analysis.

{\it{Deviatoric stress Analysis:}} Differential stress supported by a polycrystalline sample under non-hydrostatic conditions can be estimated using Singh's formalism for an axisymmetric stress state. This formalism assumes isotropic orientation of crystallites in polycrystalline sample and relies on single crystal elastic constants. In an axial DAC arrangement, the incident beam is parallel (or antiparallel) to the loading axis. The diffraction vector is the bisector of the incident and diffracted wavevectors. With the usual angle-dispersive convention, the angle between the diffraction vector and the loading axis is approximately
\begin{equation}
\psi=90^\circ-\theta,
\label{eq:axialpsi}
\end{equation}
where \(2\theta\) is the scattering angle. Thus, for the small \(2\theta\) values typical of high-energy synchrotron XRD, \(\psi\) lies close to \(90^\circ\). The azimuth around a complete
Debye--Scherrer ring does not provide a broad range of \(\psi\) in this geometry: changing ring azimuth mainly changes the direction of the scattering vector around the beam axis, not its angle to the loading axis. 
Consequently, unlike radial diffraction, a conventional axial
measurement usually cannot determine \(Q(hkl)\) by fitting a
wide \(d\)-versus-\(\psi\) curve for each reflection. Instead, one
compares the measured \(d_m(hkl)\) with the hydrostatic reference
\(d_p(hkl;P)\), evaluates the known geometry factor at
\(\psi\simeq90^\circ-\theta\), and uses the elastic model across
multiple reflections to estimate a common \(t\).

At each pressure, define
\begin{equation}
\epsilon_{hkl}^{\mathrm{ax}}=
\frac{d_m(hkl)-d_p(hkl;P)}{d_p(hkl;P)}.
\end{equation}
Then
\begin{equation}
{
\epsilon_{hkl}^{\mathrm{ax}}=
\left[1-3\cos^2\!\left(90^\circ-\theta_{hkl}\right)\right]
\frac{t}{3}
\left[
\alpha\frac{1}{2G_R^X(hkl)}
+(1-\alpha)\frac{1}{2G_V}
\right].
}
\label{eq:axialfit}
\end{equation}
Where $G_R^X(hkl)$ and $G_V$  are diffraction shear modulus in Reuss and Voigt limits. $t$ is the differential stress. For the strict Hill-modulus approximation $\alpha=0.5$, so we can replace the last factor by
\(t/[6G_H^X(hkl)]\), giving
\begin{equation}
\epsilon_{hkl}^{\mathrm{ax}}=
\left(1-3\sin^2\theta_{hkl}\right)
\frac{t}{6G_H^X(hkl)}.
\label{eq:axialHill}
\end{equation}
Here $G_H^X(hkl)$ can be estimated using single crystal elastic constants. 
For cubic symmetry, the independent stiffnesses are \(C_{11}\),
\(C_{12}\), and \(C_{44}\). The compliance tensor is obtained by
inverting the cubic stiffness matrix. In Voigt notation,
\begin{align}
S_{11}&=\frac{C_{11}+C_{12}}
{(C_{11}-C_{12})(C_{11}+2C_{12})},\\
S_{12}&=-\frac{C_{12}}
{(C_{11}-C_{12})(C_{11}+2C_{12})},\\
S_{44}&=\frac{1}{C_{44}}.
\label{eq:cubic_compliances}
\end{align}
If one defines the cubic orientation factor
\begin{equation}
\Gamma(hkl)=
\frac{h^2k^2+k^2l^2+l^2h^2}
{(h^2+k^2+l^2)^2},
\label{eq:Gamma}
\end{equation}
and the elastic anisotropy combination
\begin{equation}
S^\ast=S_{11}-S_{12}-\frac{S_{44}}{2}.
\label{eq:Sstar}
\end{equation}
The cubic Reuss diffraction shear modulus is given as
\begin{equation}
{
[2G_R^X(hkl)]^{-1}
=S_{11}-S_{12}-3S^\ast\Gamma(hkl).
}
\label{eq:GRcubic}
\end{equation}

A weighted least-squares fit of all selected reflections to
Eq.~\eqref{eq:axialfit} or Eq.~\eqref{eq:axialHill} yields the
differential stress. If \(d_p\) is not known independently, it can be
parameterized by a common pressure and a hydrostatic EOS, with the
pressure and \(t\) refined simultaneously. For cubic system, Eq. (\ref{eq:axialHill}) can be written in terms of lattice parameter $a_{hkl}$ as

\begin{equation}
a_m(hkl)=M_0+M_1
\left[3\Gamma(hkl)(1-3\sin^2\theta)\right]
\label{eq:gamma_plot}
\end{equation}
where $\Gamma(hkl)$ is same as defined earlier and 
\begin{equation}
{
t=-\frac{6M_1}
{M_0\left(S_{11}-S_{12}-\frac{S_{44}}{2}\right)}
}
\label{eq:differential_stress}
\end{equation}

Here $M_0$ and $M_1$ are the intercept and slope of linear plot providing hydrostatic lattice parameter and differential stress respectively. For pressure dependent compliance tensor components we have used pressure dependent stiffness constants for Ge-I phase from references \cite{Eryigit1996, Wang2015}.

\begin{figure}[htbp]
    \centering
    
    \begin{subfigure}[b]{0.48\textwidth}
        \centering
        \includegraphics[width=\textwidth]{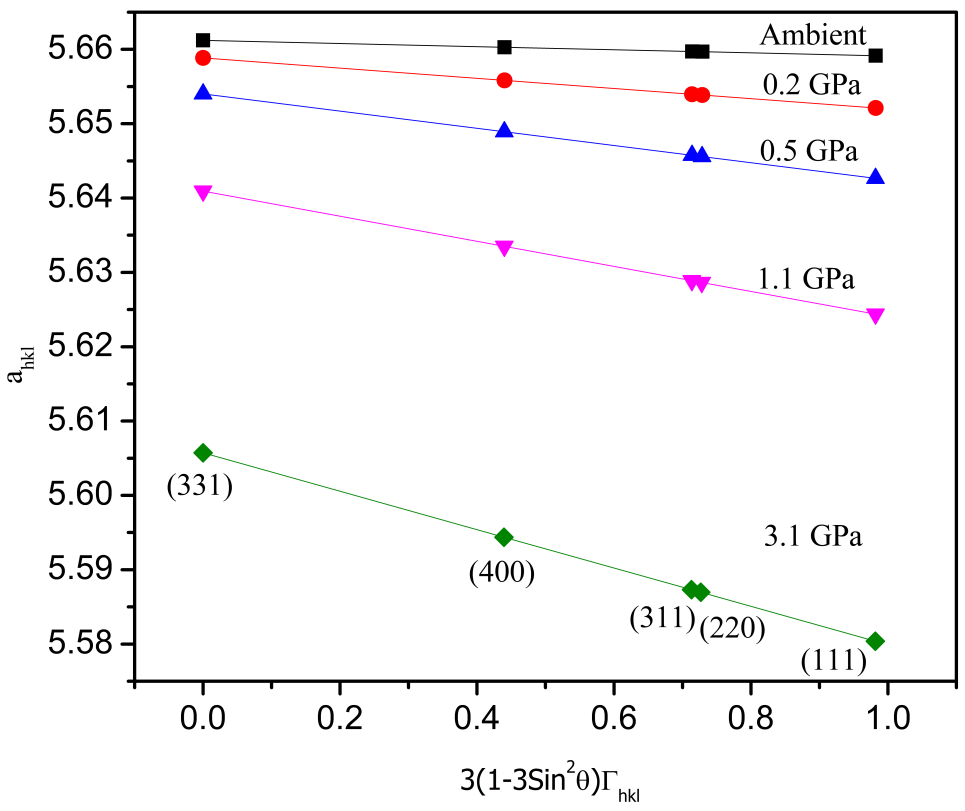}
        \caption{}
        \label{fig:gammaplot}
    \end{subfigure}
    \begin{subfigure}[b]{0.38\textwidth}
        \centering
        \includegraphics[width=\textwidth]{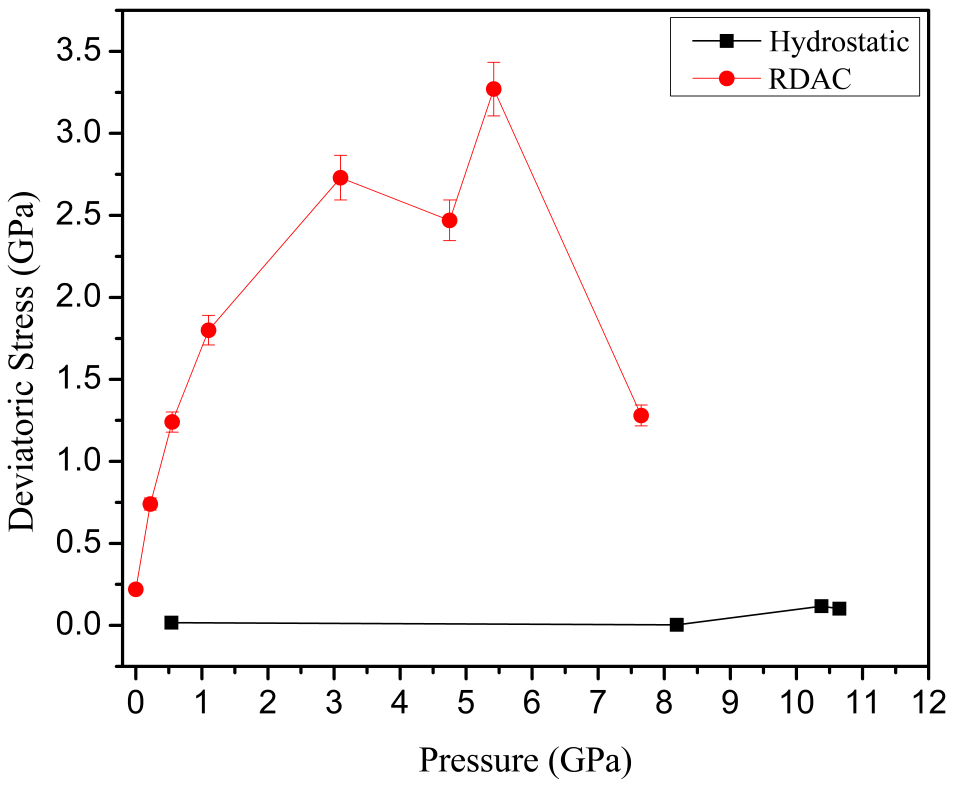}
        \caption{}
        \label{fig:XRDdeviatoric}
    \end{subfigure}
    \caption{(a) $\Gamma$ plot for estimation of deviatoric stress in Ge-I (cubic diamond) phase; (b) Deviatoric stress as a function of pressure under HHP and HP-LPD (RDAC) conditions.}
    \label{fig:main}
\end{figure}

Fig. \ref{fig:gammaplot}  and \ref{fig:XRDdeviatoric}  show gamma plot and estimated deviatoric stress in Ge-I phase. The deviatoric stress saturates to ~ 2.7 GPa at around 3 GPa indicating achievement of plastic region before before the PT initiation. This is consistent with earlier reported yield strength of polycrystalline Ge-I in literature. At higher pressures the deviatoric stress exhibit some fluctuations and finally relaxes as the PT progresses and drops to nearly 1.5 GPa at $\sim$ 7.5 GPa where Ge-II phase fraction has reached nearly 40\%. Same method was used to estimate deviatoric stresses in our HHP experiments. As can be seen in the fig. 5(b), deviatoric stress in case of HHP experiments is less than 0.1 GPa, even up to 10 GPa. 

\begin{figure}[htbp]
    \centering
    
    \begin{subfigure}[b]{0.48\textwidth}
        \centering
        \includegraphics[width=\textwidth]{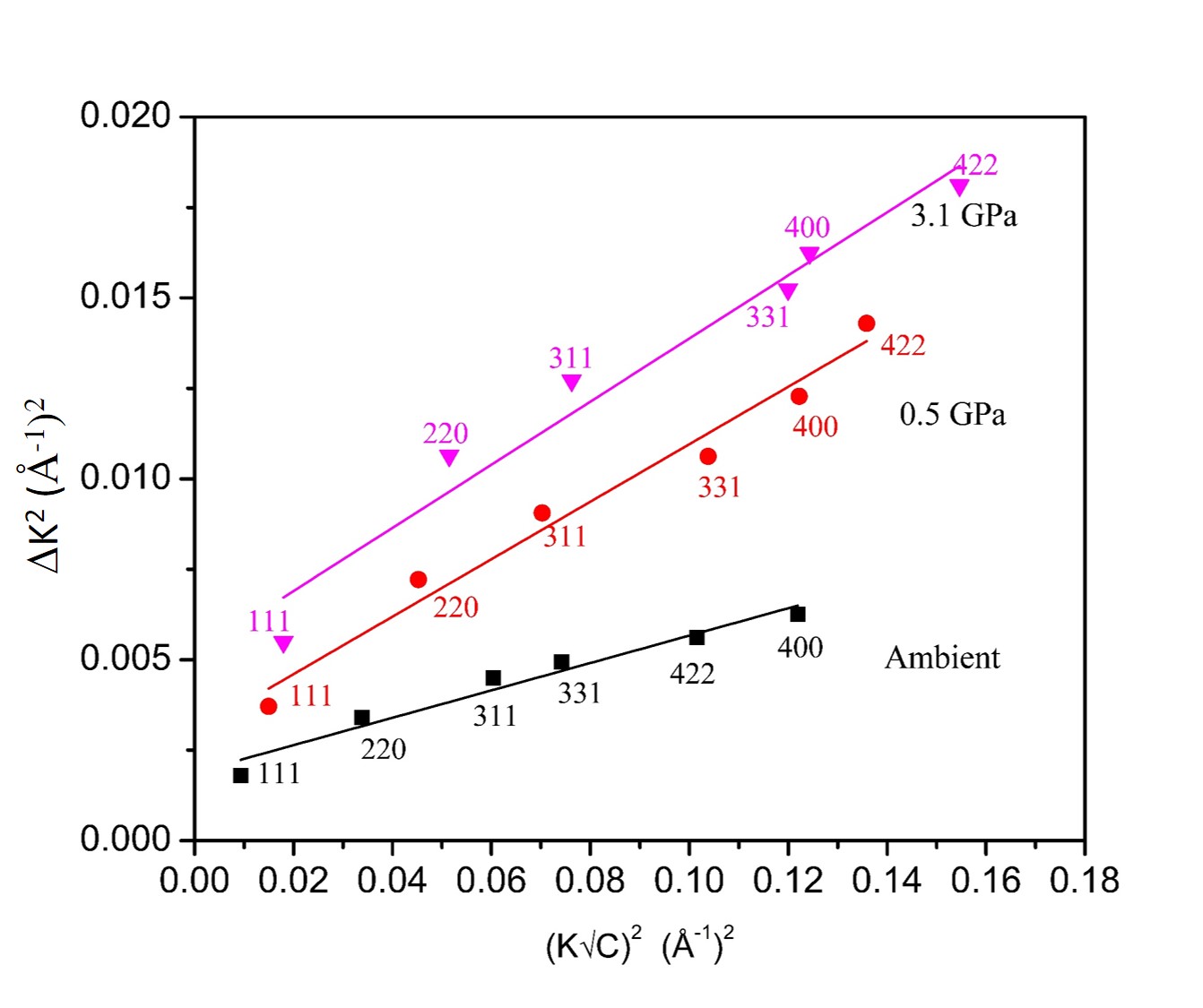}
        \caption{}
        \label{fig:mWHplot}
    \end{subfigure}
    \begin{subfigure}[b]{0.48\textwidth}
        \centering
        \includegraphics[width=\textwidth]{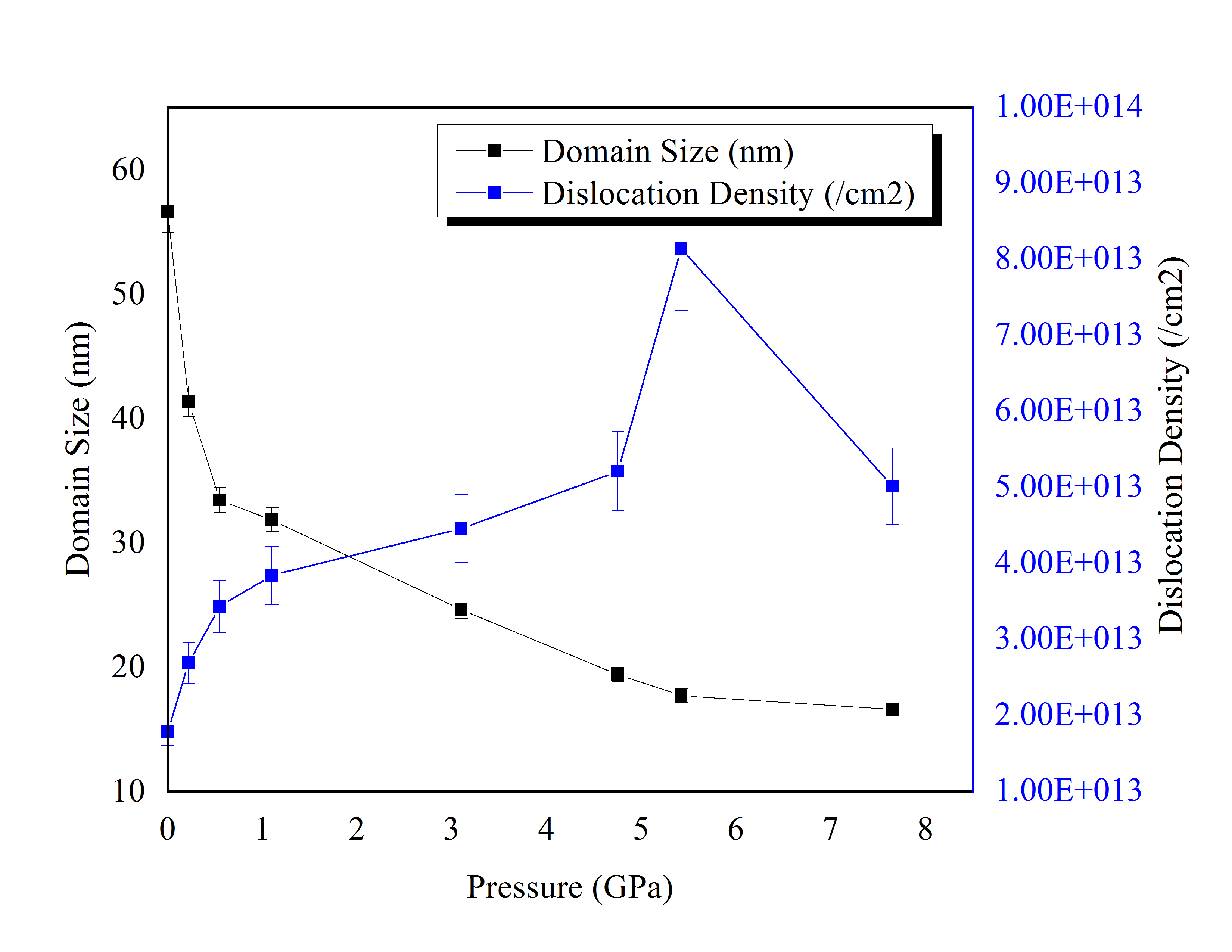}
        \caption{}
        \label{fig:sizedislocationdensity}
    \end{subfigure}
    \caption{(a) Modified Williamson-Hall plot for Ge-I at different pressures under HP-LPD conditions; (b) Coherent crystalline domain size and dislocation density in Ge-I at different pressures as estimated using mWH plots.}
    \label{fig:mWHandDD}
\end{figure}

{\it{Dislocation density and domain size estimation:}} To gain further insights into the microstructural evolution we estimated the dislocation density and coherent crystalline domain size using broadening of diffraction peaks. In plastically deformed crystals, the strain broadening generated by dislocations is generally anisotropic: reflections with different crystallographic orientations need not exhibit the same broadening, even at comparable diffraction-vector magnitudes. Hence for reliable estimates one need to use the modified Williamson-Hall (mWH) method which accounts for this effect through the average dislocation contrast factor \cite{UngarDragomir1999,UngarEtAl2001}. In the mWH approach, the usual WH abscissa is modified by a reflection-dependent factor
\(\overline{C}_{hkl}^{1/2}\). The method estimates an effective coherent-domain size and a dislocation-related broadening parameter.
If \(\theta_{hkl}\) be the Bragg angle, \(\lambda\) the X-ray wavelength, and \(\beta_{hkl}\) the specimen contribution to the measured line breadth
in radians of \(2\theta\). A common reciprocal-space convention is
\begin{align}
K_{hkl} &= \frac{2\sin\theta_{hkl}}{\lambda},\\
\Delta K_{hkl} &= \frac{\beta_{hkl}\cos\theta_{hkl}}{\lambda}.
\end{align}
Here \(K\) and \(\Delta K\) have dimensions of inverse length. The breadth \(\beta\) should preferably be the integral breadth. The displacement field of a dislocation changes the phase of X-rays
scattered by the crystal. The resulting mean-square lattice strain sampled by a particular reflection depends on the direction of the diffraction vector \(\bm{g}\), the Burgers vector \(\bm{b}\), the dislocation-line direction \(\bm{u}\), and the elastic anisotropy. A dislocation contrast factor \(C_{hkl}\) quantifies this orientation dependence of these active systems and dislocation characters. For a texture free cubic polycrystalline, the average contrast factor is commonly expressed in the compact form
\begin{equation}
\overline{C}_{hkl}
= \overline{C}_{h00}\left(1-qH_{hkl}^{2}\right),
\label{eq:cubicC}
\end{equation}
where
\begin{equation}
H_{hkl}^{2} =
\frac{h^{2}k^{2}+h^{2}l^{2}+k^{2}l^{2}}
     {(h^{2}+k^{2}+l^{2})^{2}}.
\label{eq:H}
\end{equation}
The parameter \(\overline{C}_{h00}\) sets the scale of the contrast factor,
while \(q\) describes its dependence on reflection orientation and is
sensitive to the elastic constants and dislocation character. 
An often-used approximate quadratic form of mWH Eq. is
\begin{equation}
(\Delta K_{hkl})^{2}
\simeq \left(\frac{0.9}{D}\right)^{2}
+\frac{\pi}{2}M^{2}b^{2}\rho\,
K_{hkl}^{2}\overline{C}_{hkl},
\label{eq:mWHquadratic}
\end{equation}
where $D$ is coherent crystalline domain size,  \(b=|\bm b|\) is the Burgers-vector magnitude, \(\rho\) is the
dislocation density, and \(M\) is a dimensionless  parameter describing
the effective arrangement/correlation length of dislocations. In the
common parameterization,
\begin{equation}
M=R_{\mathrm{e}}\sqrt{\rho},
\label{eq:M}
\end{equation}
where \(R_{\mathrm{e}}\) is an effective outer cut-off radius of the
dislocation strain field. Typically \(M\) is considered equal to 1 for significant screening by neighboring dislocations. A linear fit to the plot of $(\Delta K_{hkl})^{2}$ vs $K_{hkl}^{2}\overline{C}_{hkl}$ provides $D$ and $\rho$. For the HP-LPD experiments, estimated dislocation density and crystalline domain size using mWH method are plotted in Fig. \ref{fig:mWHandDD}. The average domain size sharply reduces from $\sim$ 60 nm to 30 nm in 1 GPa and sequentiality reduces to nearly 20 nm at about 7.8 GPa. The dislocation density increases by a factor of 7, from $1.6$x$10^{13}$ per $cm^2$ at ambient pressure to nearly $8$x$10^{13}$ per $cm^2$ at $\sim$5.5 GPa. At further higher pressure similar to the deviatoric stress behaviour, the dislocation density reduces to $5$x$10^{13}$ per $cm^2$. As the PT progress, regions with high dislocation density may have transformed to the Ge-II phase. A reliable estimate of dislocation density in Ge-II phase could not made due to limited peaks.

\begin{figure}[h!]
\includegraphics[width=0.6\linewidth]{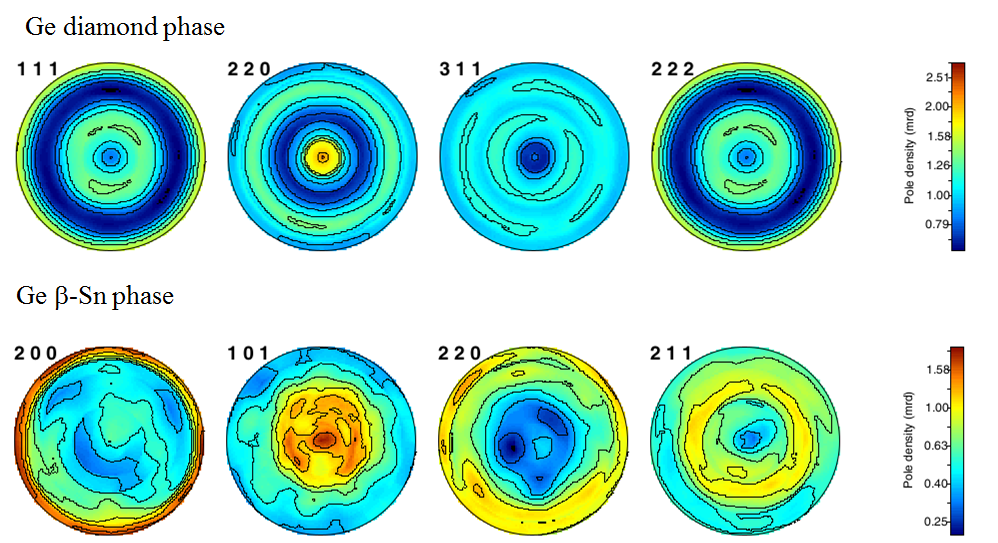}
\caption{Pole figures of a few representative $hkl$ planes for Ge-I (cubic diamond) and Ge-II ($\beta-Sb$) phases. }
\label{fig:polefigure}
\end{figure}

\begin{figure}[h!]
\includegraphics[width=0.6\linewidth]{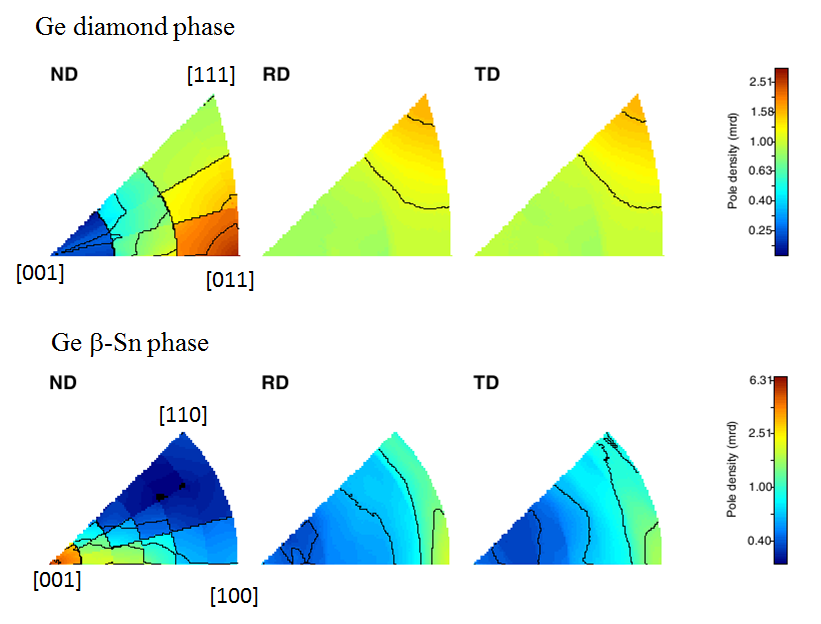}
\caption{Inverse pole figures in normal and transverse directions for Ge-I (cubic diamond) and Ge-II ($\beta-Sb$) phases.}
\label{fig:invsersepolefigure}
\end{figure}

{\it{Texture anslysis:}} Plastic deformation at high-pressures are expected to introduce preferred orientation in sample. the 2DXRD data recorded at various load-shear conditions were analyzed using MAUD software using E-WIMV texture model with none symmetry model for both the Ge-I and Ge-II phases. As can be seen in Fig. \ref{fig:polefigure}, both the phases exhibit nearly fiber symmetry and multiples of random distribution (mrd) value more than 1. Pole figures of various hkl planes, show preferred orientation of \{110\} planes along load axis and \{111\} planes perpendicular to load axis for the Ge-I phase, whereas for Ge-II, \{101\} planes along load axis and \{100\} planes perpendicular to load axis. The normal direction (ND) inverse pole figures (Fig. \ref{fig:invsersepolefigure}), which is along the load axis, shows correspondence between [011] direction of diamond phase and [001] of the $\beta-Sn$ phase. This orientation relationship (OR) is prima facie consistent with the homologous PT in Si reported earlier. The most explicit experimental OR reported is for shock-compressed, (100)-oriented single-crystal Si: $[001]_{\beta}\parallel[100]_{\rm DC}$, with the tetragonal $c$-axis aligned with the compression direction \cite{Pandolfi2022}. The subscripts ``DC'' and ``$\beta$'' identify directions or planes in the diamond-cubic parent and $\beta-Sn$ daughter phase, respectively. This OR corresponds to four symmetry-related Si-II orientation variants with 45-degree rotation of the $\beta-Sn$ basal axes relative to the corresponding orthogonal cubic axis directions. Chen \emph{et al.} combined molecular-dynamics simulations, crystallographic theory generalized to strained crystals, and in-situ real-time Laue diffraction to study the Si-I to Si-II transformation \cite{Chen2022}. Their work emphasizes that the transformation involves large, anisotropic transformation strains and complex interfacial/nanostructural evolution. The OR between parent and product lattices should therefore be distinguished from the habit plane or the local orientation of a transformation interface. A specified OR does not, by itself, uniquely determine the habit plane. First-principles calculations by Ga\'al-Nagy and Strauch explicitly investigated the DC-to-$\beta$-Sn transition in both Si and Ge under hydrostatic and nonhydrostatic pressure, including the influence of nonhydrostatic stress on transition pressures and enthalpy barriers \cite{GaalNagyStrauch2006}. This study provide valuable insight about the transformation pathways and stress sensitivity, but does not establish OR explicitly. To find out OR in our study we obtained orientation distribution function (ODF) from MAUD analysis for both Ge-I and Ge-II phases at P7 (pressure $\sim$ 7.8 GPa) where Ge-II phase fraction reached nearly 40\%. To get OR, we sampled several parent orientations from the measured parent phase ODF, applied a trial daughter-to-parent crystal-frame rotation, evaluated the daughter ODF at the corresponding orientations, and maximized a weighted correlation score. Symmetry-distinct maxima were retained and subsequently expressed using approximate low-index direction and plane correspondences. Finally only those  plane and direction pairs were shortlisted where the zone law was satisfied in both phases. This method does not provide exact grain level OR but a reasonable statistical texture correspondence. The most probable OR candidate turns out to be
\begin{align}
 (1\,\bar 2\,3)_{CD}&\parallel(0\,1\,1)_\beta,\\
 [1\,2\,1]_{CD}&\parallel[1\,\bar 1\,1]_\beta.
\end{align}
The plane mismatch is $0.2752^\circ$ and the direction mismatch is $0.5787^\circ$, with zero zone deviations in both phases. When compared with earlier reported OR between the cubic diamond and $\beta-Sn$ phases, we found our OR to be very close to the $\Sigma3$-twin-accommodated Bain reference OR reported by Chen \emph {et. al} \cite{Chen2022}. This OR is defined as a $60^\circ$ rotation about a parent $\langle111\rangle_{\rm cd}$ axis applied to the primary Bain correspondence.The  disorientation angle between our OR and the one reported by Chen \emph {et. al} is $\Delta\theta_2=6.0726^\circ$ which is plausible.

\begin{figure}[h!]
\includegraphics[width=0.6\textwidth]{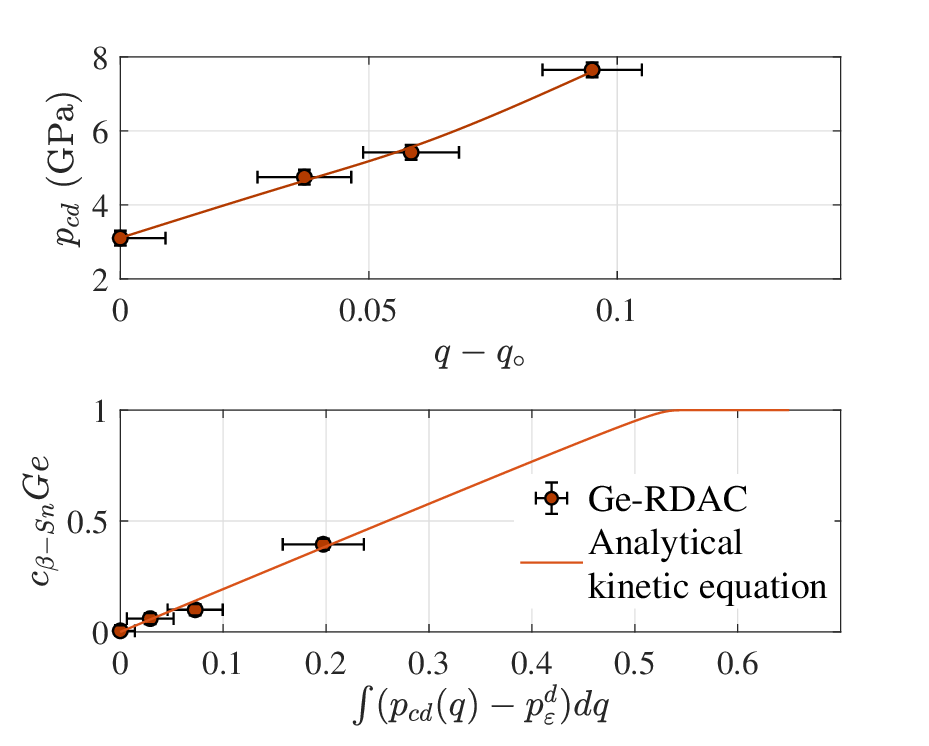}
\caption{Plastic strain induced kinetics of Ge-I $\to$ Ge-II  phase transition in germanium. }
\label{fig:kinetics}
\end{figure}

{\it{Kinetics of strain induced PT:}} Our scanning XRD measurements across RDAC culet show Ge-I $\to$ Ge-II PT initiation pressure to be independent of radial position from the center of culet. The load-shear conditions are quite different at center and the edge. With increasing loading conditions phase fraction of Ge-II increases with pressure and accumulated plastic strain. Hence the Ge-I $\to$ Ge-II PT falls into the category of strain-induced PT  can be ascribed by a strain-controlled kinetic equation, derived based on nanoscale mechanisms \cite{LevitasPRB2004,Levitas2004} and quantitatively confirmed experimentally for $\alpha-\omega$ PT in Zr \cite{PandeyActa2020,Levitas-etal-NatCom-23,DharNPJ2024}.

After suitable simplifications and modifications, the governing equation for the forward Ge-I $\to$ Ge-II PT, valid for pressures $p>p_\varepsilon^d$, is expressed as \cite{LevitasPRB2004,Levitas2004}:

\bey
\frac{dc}{dq}
=
kB\,\frac{1-c}{c+(1-c)B}
\,
\frac{p(q)-p_{\varepsilon}^{d}}
     {p_{h}^{d}-p_{\varepsilon}^{d}}; \qquad p \geq p_\varepsilon^d.
\label{eq:kinetics}
\eey
Here, $B=
\left(
\frac{\sigma_y^{\mathrm{hcp}}}
     {\sigma_y^{\mathrm{bcc}}}
\right)^w$ , $q$ is the accumulated plastic strain, $p_h^d$ and $p_\varepsilon^d$ represent the minimum pressures required for the onset of pressure-induced and strain-induced PT, respectively. The parameter $k$ is associated with the rate of transformation, and $p (q)$ represents the pressure -- the accumulated plastic strain path followed by a material particle. 
      The original formulation in \cite{LevitasPRB2004,Levitas2004} also contained a term accounting for the reverse strain-induced PT, which has been omitted in equation \ref{eq:kinetics} based on the assumption that in our experiments strain-induced reverse PT in Ge does not occur.  Accumulated plastic strain $q$ at each radial position can be calculated as $q=\ln\left(\frac{h_o}{h}\right)$ , where $h_o$ and $h$ represent the initial and current thickness of the Ge at the concerned radial position, respectively. This approximation is valid close to the sample's center, where contact friction is not well developed based on the results of FEM simulations \cite{PandeyActa2020, Levitas-etal-NatCom-23,DharNPJ2024}. 
    The integrated form of Eq.(\ref{eq:kinetics}) is
\bey
c (B-1) - \ln (1-c)=   \frac{kB}{p_h^d  -  p_\vep^d} \int_{q_0}^q (p_\alpha (q) -  p_\vep^d)  dq, 
\label{l-g-5}
\eey
where $q_0$ corresponds to initiation of the strain-induced PT at the given radial point at $p=p_\vep^d$. 

To analyse the kinetics of the strain-induced PT, we have used central XRD data and a threshold phase fraction of 0.01 was set to define the onset of the forward Ge-I $\to$ Ge-II PT. Using pressure values estimated from lattice constant of Ge-I phase and its equation of state, pressure versus accumulated plastic strain $p(q)$ curve was obtained by fitting a smooth spline to the observed data points (Fig. \ref{fig:kinetics}).  From XRD measurements, the $p_\vep^d$ and $p_h^d$ are considered as 3.1 GPa and 10.4 GPa, respectively.  Subsequently phase fraction $c$  versus  $\int \left( p(q) - p_\epsilon^d \right)  dq $ data were fitted to obtain the kinetic parameter, $k$ which turns out to  be 14.2. Previously, we found this for $\alpha-\omega$ PT in Zr \cite{PandeyActa2020, Levitas-etal-NatCom-23,DharNPJ2024}; confirmation  for Ge-I $\to$ Ge-II PT in germanium implies that this is a general rule for various metals and non-metallic materials.

\begin{figure}[htbp]
    \centering
    
    \begin{subfigure}[b]{0.48\textwidth}
        \centering
        \includegraphics[width=\textwidth]{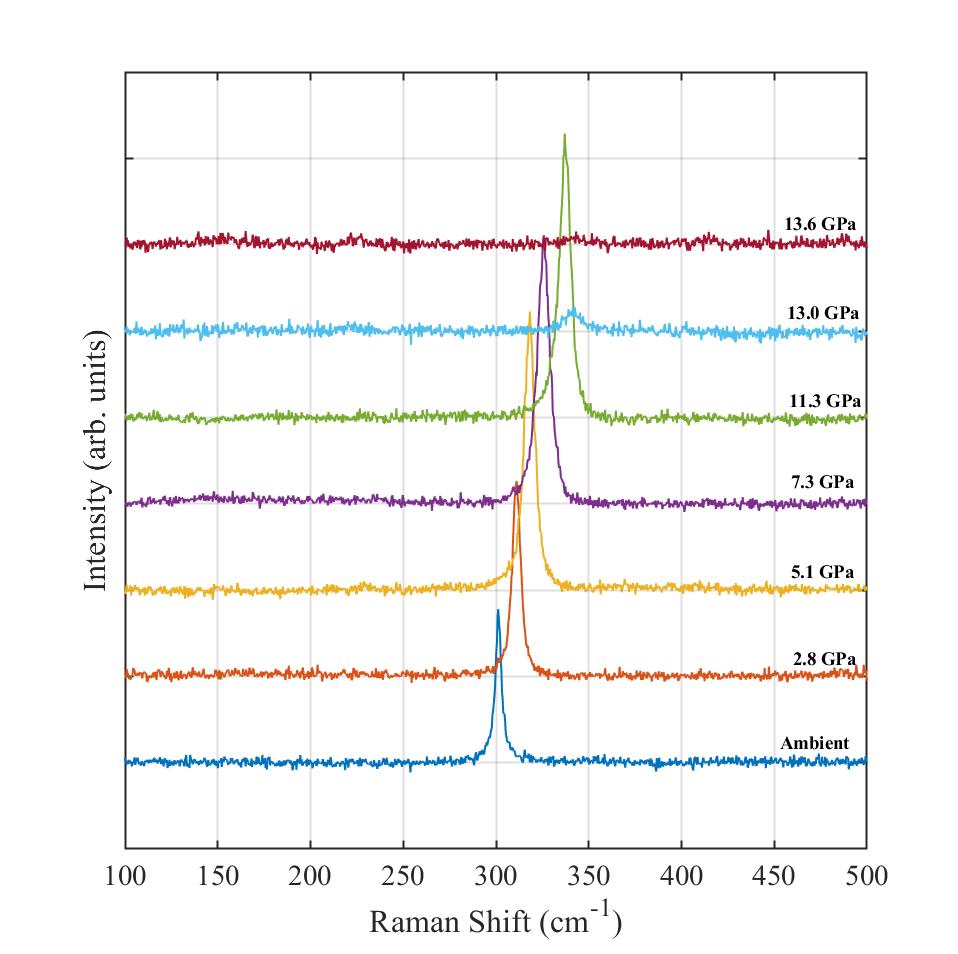}
        \caption{}
        \label{fig:RamanstackHHP}
    \end{subfigure}
    \hfill 
    \begin{subfigure}[b]{0.48\textwidth}
        \centering
        \includegraphics[width=\textwidth]{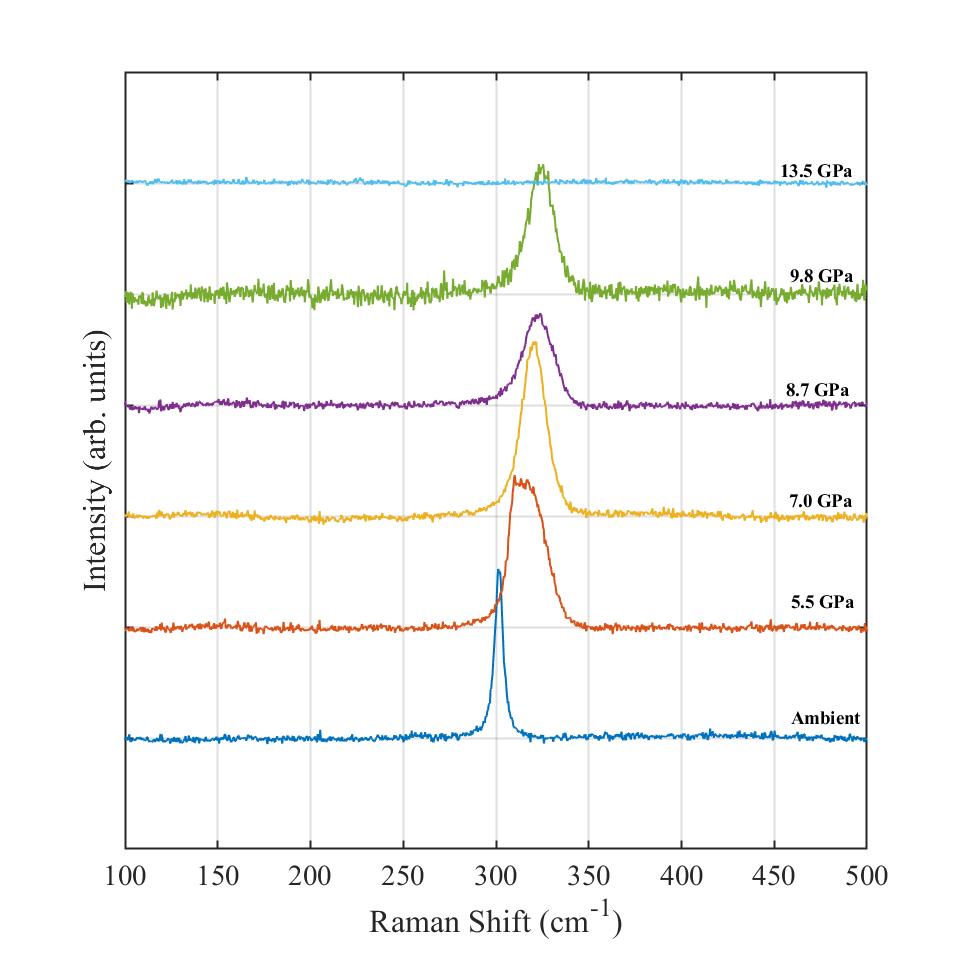}
        \caption{}
        \label{fig:RamanstackHPSPD}
    \end{subfigure}
    \caption{Raman spectrum of germanium at a few representative pressures under (a) HHP  and (b) HP-LPD conditions.}
    \label{fig:main}
\end{figure}

\subsection{Raman Spectroscopy}
Similar to XRD measurements, Raman spectroscopy measurements show signature of Ge-I $\to$ Ge-II PT as reduction in the peak intensity of triply degenerate $T_{2g}$ mode. For both HHP and HP-LPD cases, the Raman peak completely disappears at $\sim$ 13.5 GPa, suggesting nearly same PT completion pressure. Ge-II being a metallic phase does not show any Raman signature. As can be seen in fig. \ref{fig:RamanstackHHP} and  \ref{fig:RamanstackHPSPD}, the $T_{2g}$ mode gradually undergoes blue shift with pressure for both the cases, but  broadens significantly in case of HP-LPD. The broadening is due to deviatoric stresses in case of HP-LPD which removes the degeneracy of the Raman mode. The HHP data can be used to estimate pressure dependence of Raman shift in $T_{2g}$ mode in Ge-I phase. For HP-LPD case, the splitting in the Raman mode can be estimated using phonon deformation potentials \cite{Peng2009,Etzelstorfer2017}. As the Ge sample was polycrystalline, under HP-LPD conditions there may be a considerable heterogenities in deviatoric stresses at grain level. So we used a statistical model for estimating the distribution of grain-level deviatoric stresses in polycrystalline germanium under HP-LPD conditions. The model combines (i) axisymmetric macroscopic deviatoric stress tensor as estimated using XRD measurements, (ii) grain-specific elastic strains calculated using the Reuss approximation (which is a valid approximation during plastic deformation) and cubic elastic constants, (iii) strain-induced splitting of the triply-degenerate optical phonon using phonon deformation potentials, (iv) crystallographic Raman selection rules, and (v) convolution of the weighted phonon-frequency distribution with a Voigt line-shape function. The grain-level stress is assumed to be a lognormal distribution. Pressure and the stress-distribution parameters were estimated by sequential one-dimensional bounded minimizations. As pressure dependent phonon deformation potentials are not available in literature, we approximated their pressure-dependence using pressure-dependent Raman shift as obtained from our HHP experiments and pressure dependent elastic constants available in literature \cite{Eryigit1996, Wang2015}. Same method can also be used for the HHP case to account for slight peak broadening arising due to  solidification of PTM under pressure and emergence of deviatoric stresses. 

\begin{figure}[htbp]
    \centering
    
    \begin{subfigure}[b]{0.3\textwidth}
        \centering
        \includegraphics[width=\textwidth]{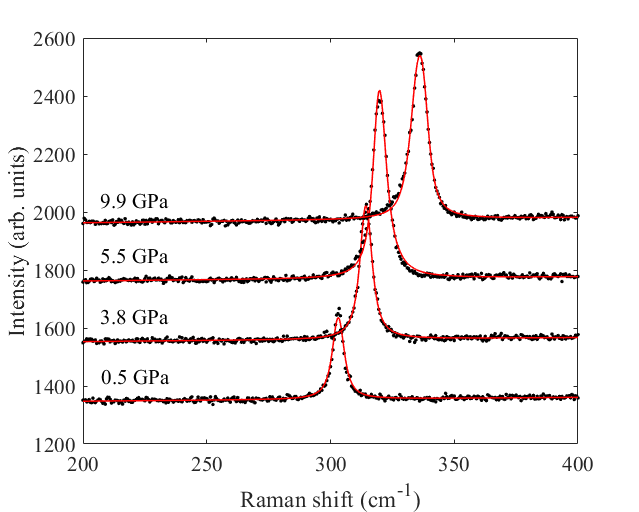}
        \caption{}
        \label{fig:RamanHHPfitting}
    \end{subfigure}
    \begin{subfigure}[b]{0.3\textwidth}
        \centering
        \includegraphics[width=\textwidth]{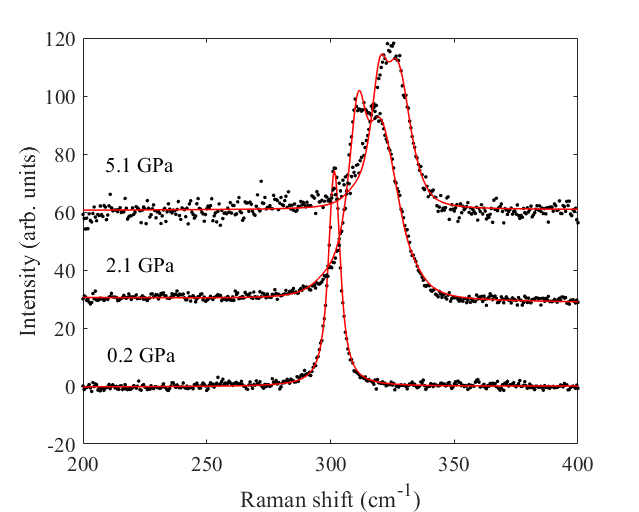}
        \caption{}
        \label{fig:RamanHPSPDfitting}
    \end{subfigure}
    \begin{subfigure}[b]{0.32\textwidth}
        \centering
        \includegraphics[width=\textwidth]{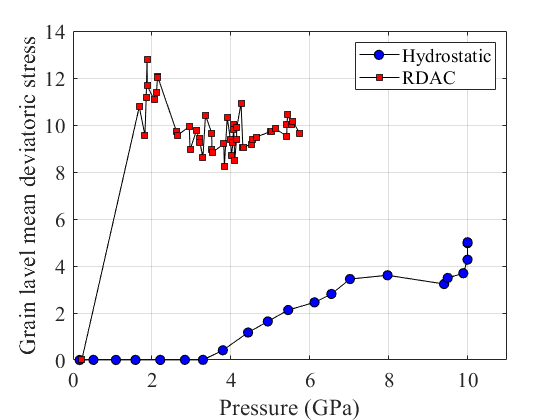}
        \caption{}
        \label{fig:deviatoricstressRaman}
    \end{subfigure}
    \caption{Fittings to the Raman spectrum of Ge-I under (a) HHP and (b) HP-LPD conditions; (c) Estimated mean deviatoric stress under HHP and HP-LPD conditions. }
    \label{fig:Ramandeviatoricstress}
\end{figure}

This procedure very nicely fits the broadened Raman peaks for the HP-LPD case. Fig. \ref{fig:RamanHHPfitting},\ref{fig:RamanHPSPDfitting} and \ref{fig:deviatoricstressRaman} show Raman peak fitting for both HHP and HP-LPD case and estimated mean grain lebel deviatoric stress in Ge. The mean deviatoric stress estimates from Raman spectrosocpy reached a saturation level of 11 GPa at  macro pressures as low as 2 GPa which is nearly three times larger than the deviatoric stress estimates from XRD measurements. This is understandable as unlike XRD which provides thickness averaged info of deviatoric stresses depending on macro-strain estimated from shift in XRD peaks, Raman technique is more sensetive to local stresses. Also since Ge is opaque, the estimated grain level deviatoric stress estimates is mostly from sample-anvil contact surface.   

\subsection{EXAFS measurements}

Similar to Raman scattering the EXAFS measurements provide more insights about the local structure evolution across Ge-I $\to$ Ge-II PT. The EXAFS signal, $\chi(k)$, was obtained by subtracting the pre-edge background from the measured absorption coefficient, followed by normalization of the EXAFS oscillations with respect to the absorption edge step. The pseudo-radial distribution function around the absorbing Ge atom was obtained by Fourier transforming the extracted EXAFS signal using a Hanning window over the k-range of 3-11 $\AA^{-1}$. The backscattering amplitudes and phase shifts were calculated using the FEFF6 code. Two structural models were considered to determine the local atomic environment around the Ge atom. The first model was based on the Ge-I (fourfold coordination), with space group $Fd\bar{3}m$, whereas the second model was based on the Ge-II structure (sixfold coordination), with space group $I4_1/amd$.

In Ge-I phase, the Ge atom has four equivalent nearest-neighbour Ge atoms, resulting in a single Ge-Ge bond-distance distribution. In contrast, the Ge-II phase exhibits six nearest-neighbour Ge atoms with a split coordination shell comprising four Ge atoms at a shorter distance and two Ge atoms at a longer distance, commonly referred to as a (4+2) coordination configuration.

During the EXAFS fitting procedure, the coordination numbers were kept fixed according to the respective structural models. The amplitude reduction factor, $S_0^2$ = 0.98, and the energy shift parameter, $\Delta E_0$ = 5.6 eV, were also kept constant over the entire pressure range. These parameters were determined from the best fit to the ambient-pressure EXAFS data. The Ge-Ge bond distances and the Debye Waller factor, $\sigma^2$ , were the only parameters allowed to vary during the subsequent fitting procedures. The reduced chi-square $\chi^2$ was used as a quantitative measure of the goodness of fit.

\begin{figure}[h!]
\includegraphics[width=0.8\linewidth]{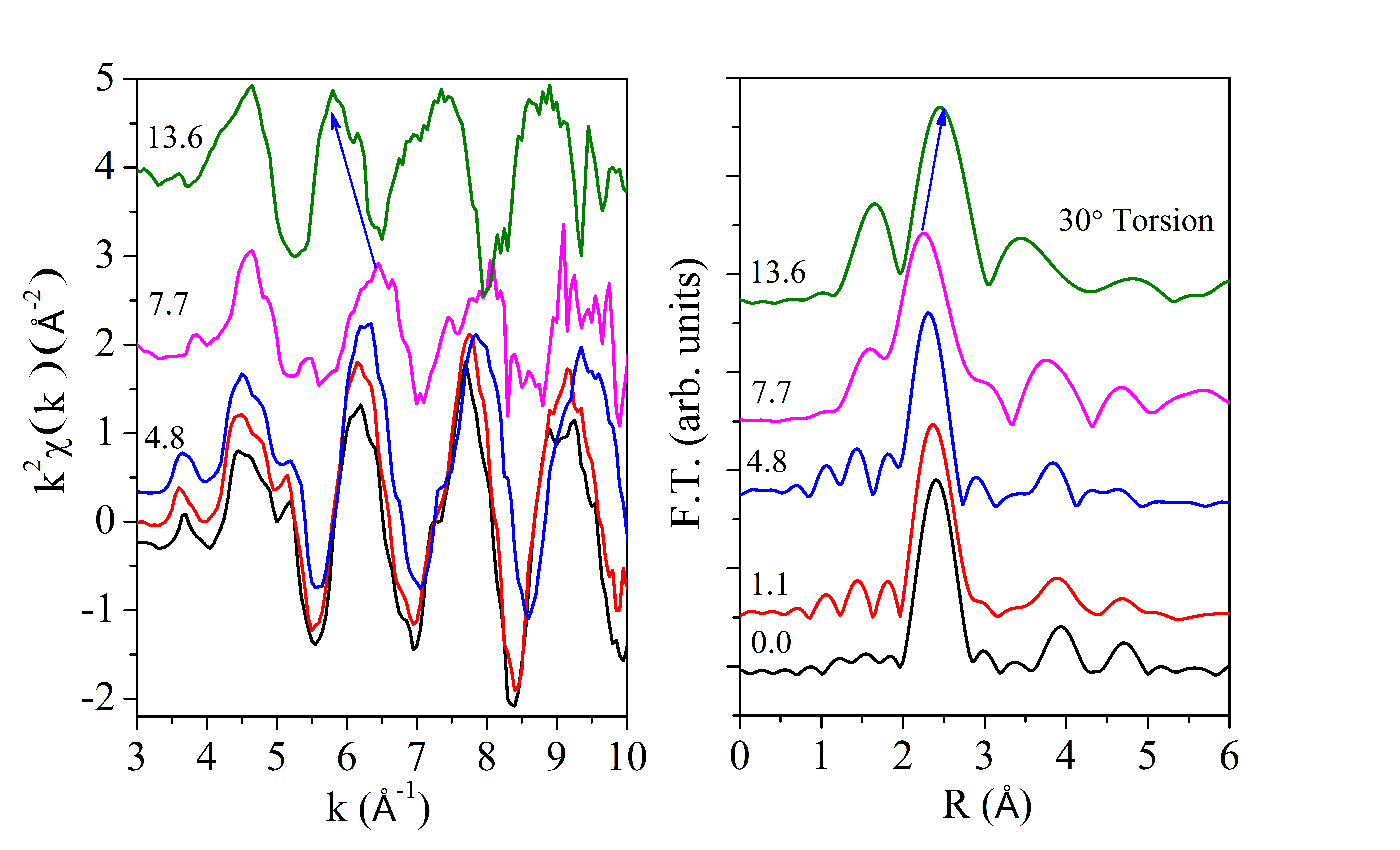}
\caption{Evolution of Ge K-edge XAS extracted $k^2\chi(k)$ signals (vertically shifted) with pressure and Moduli of the Fourier transform of the experimental EXAFS spectra (R) as the pressure increases. The arrow shows the change in nearest neighbour distance.}
\label{fig:EXAFSanalysis}
\end{figure}

\begin{figure}[h!]
\includegraphics[width=0.8\linewidth]{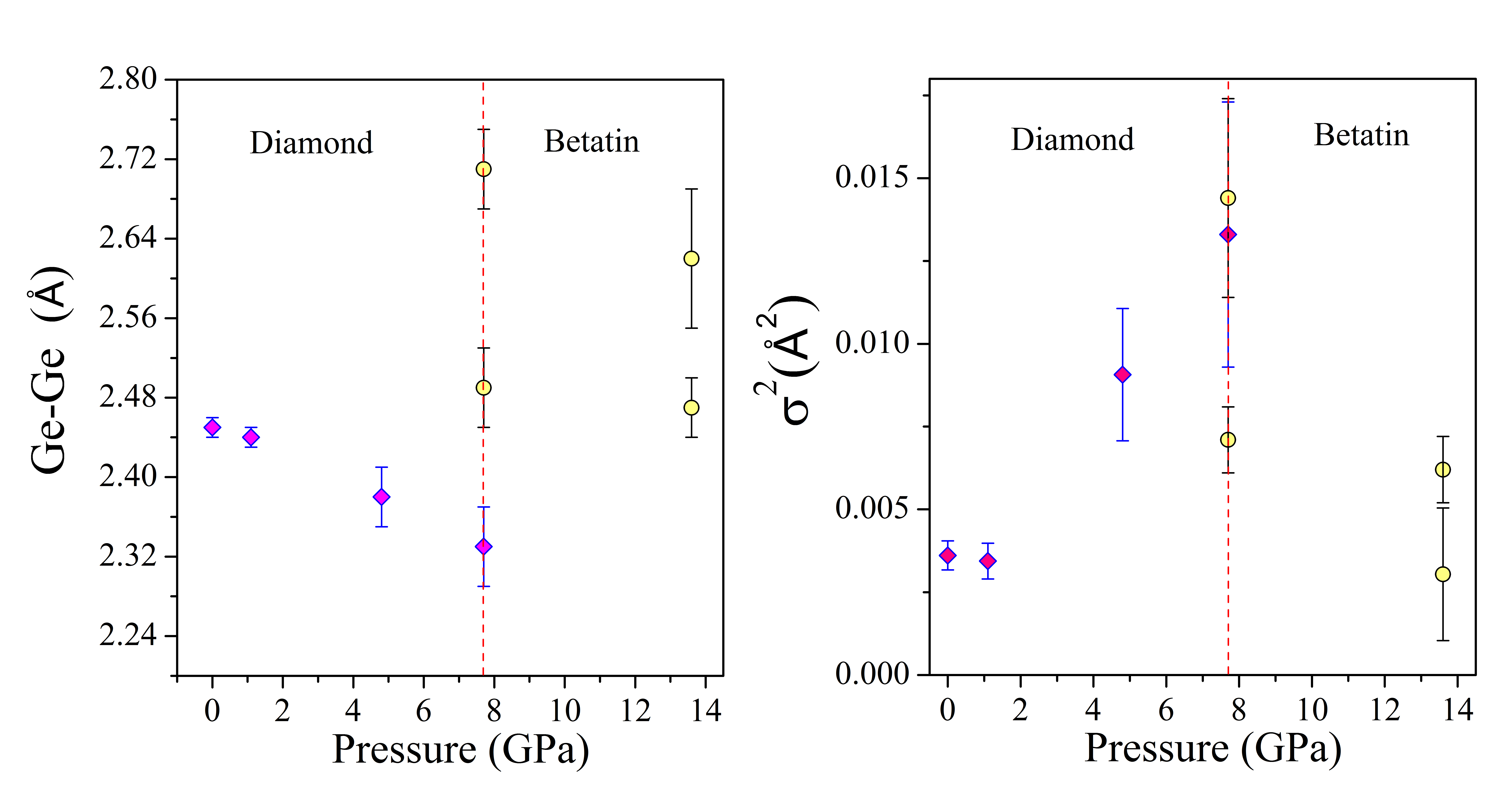}
\caption{Ge-Ge bond  length and $\sigma^2$  for both G-I and Ge-II phases as a function of pressure under HP-LPD conditions.}
\label{fig:bondlengthsigma}
\end{figure}

For pressures below 7.7 GPa, the EXAFS data were fitted exclusively using the Ge-I-structure model, whereas at 13.6 GPa, only the Ge-II structural model was considered. At 7.7 GPa, both structural models were considered in the fitting procedure to evaluate the local structural environment and assess the coexistence of the two phases. The 4 to 6 coordination change resulting in slight increase in bond length across the PT is clearly evident in Fig. \ref{fig:EXAFSanalysis} showing radial distribution function in momentum and real space. The nearest neighbor bond distance first reduces from 2.465 $\AA$ to 2.32 $\AA$ at $\sim$ 7.7 GPa in the Ge-I phase (Fig. \ref{fig:bondlengthsigma}). At this pressure, bond distances in Ge-II phase are found to be 2.48 and 2.72 $\AA$. 

The Debye Waller factor, $\sigma^2$ in general may have both static as well as thermal contributions and represents the bond length variance. Under Gaussian approximation, one case split this variance into sum of static and dynamic or thermal disorder. Static disorder may further be split into disorder due to macro-deviatoric stresses and local disorder due to defects.

\bey
\sigma^2=\sigma^2_{thermal}+\sigma^2_{stress}+\sigma^2_{defects}
\label{sigmasq}
\eey

The overall  $\sigma^2$ parameter in our study is 0.0036 at ambient pressure which slightly reduced at 1 GPa (Fig. \ref{fig:bondlengthsigma}). Above this pressure it steeply increases to $\sim$ 0.013 at $\sim$ 7.8 GPa. 
Yoshiasa et al. have estimated the EXAFS Debye-Waller factors for both Ge-I and Ge-II phases \cite{Yoshiasa1999}. For the Ge-I phase, ambient temperature  $\sigma^2_{thermal}$ is estimated as 0.00285 $\AA^2$ at ambient pressure, which reduced to 0.00266 $\AA^2$ at 9 GPa. $\sigma^2_{stress}$ can be estimated from macro-elastic strain arising due to macro-deviatoric stresses. Our XRD data suggests a saturated  deviatoric stress of $\sim$ 2.7 GPa.

\begin{figure}[h!]
\includegraphics[width=0.6\linewidth]{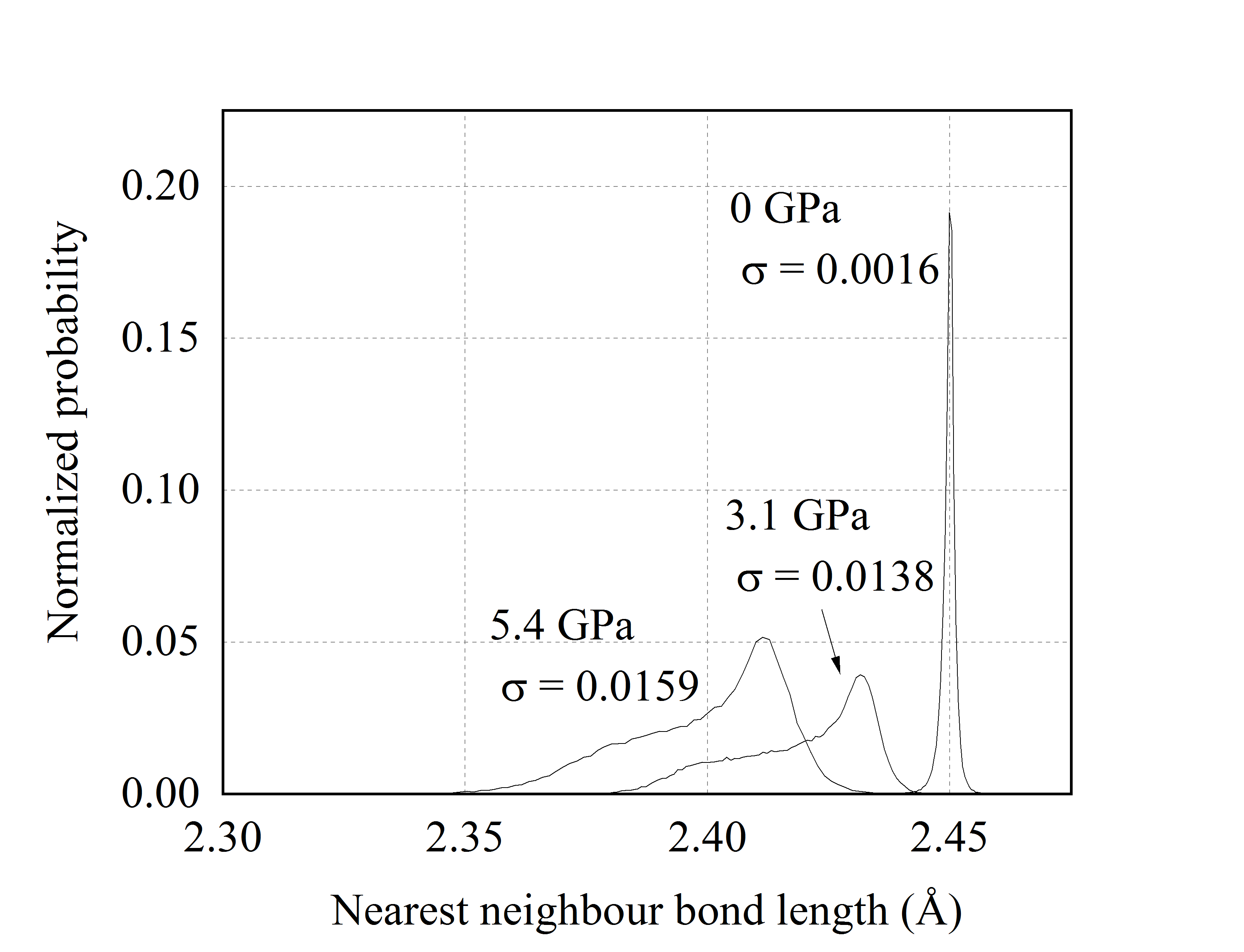}
\caption{Nearest neighbour bond length distribution in polycrystalline Ge-I under deviatoric stresses estimated using XRD measurements.}
\label{fig:bondlengthdistribution}
\end{figure}

Using pressure dependent single crystal elastic constants Ge-I \cite{Lheureux2000,Eryigit1996}, we have estimated nearest neighbour bond length distribution in polycrystalline sample at different pressures assuming random distribution of grain orientation (see Fig. \ref{fig:bondlengthdistribution}). At 5.4 GPa estimated $\sigma_{stress}$ turns out to be 0.0159 providing $\sigma^2_{stress}$ as 0.00025 which is even less than thermal contribution. Hence the major contribution to the fitted overall $\sigma^2$ is coming from the defects. Using eqn. \ref{sigmasq},  $\sigma^2_{defects}$ at this pressure turns out to be 0.005 or $\sigma=0.071$. To get this much value of $\sigma$ in bond length distribution, deviatoric stresses should be nearly 4.5 times higher, $\sim$ 12-13 GPa. Theoretically, ideal shear and tensile strength for Ge-I has been estimated to be 4.5 GPa and 14 GPa, respectively \cite{Roundy2001}. So this much stress should be highly localized and might be arising at dislocation core or pile ups. Under HP-LPD dislocation density has significantly increased giving rise to increased population of such stress concentrators, hence this is highly plausible. One can estimate edge-dislocation stress  as a function of distance from its core as

\bey
\tau(r)\sim
\frac{\mu b}{2\pi(1-\nu)r}
\label{sigmasq}
\eey
where $\mu$, $b$, $\nu$ and $\tau$ are shear modulus, Burgers vector, Poission's ratio and edge dislocation stress respectively. Using earlier reported values of $\mu$ and $\nu$ \cite{Wortman1965} and $b$ as $a/\sqrt{2}$ where $a$ is lattice parameter of Ge-I at given pressure, estimate value for $\tau$ turns out vary from $\sim$ 14 GPa to 3 GPa as $r$ changes from $b$ to $4b$. Even if we consider stress at $4b$ distance from core, 4-5 dislocation pileup should be sufficient to bring in instability of Ge-I phase. Hence observed $\sigma^2_{defects}$ in our study is primarily corresponding to this stress concentrators which have nearly reached the limiting values. These estimates are consistent with the grain level deviatoric stress estimation from Raman measurements. Hence our Raman and EXAFS study very well capture the stress concentrators and validate the hypothesis of strain induced phase transitions progressing through continuous generation of these stress concentrators during plastic deformation. As the PT progresses these regions undergoes relaxation due to PT. At $\sim$ 13.5 GPa, when Ge completely transforms to Ge-II phase, the $\sigma^2$ reduces to nearly thermal values.

\section{Conclusions}
Our combined, XRD, Raman and EXAFS  measurements under both HHP and HP-LPD conditions,  demonstrate a strong influence of plastic deformation on the $cubic\to\beta-Sn$ PT behavior of germanium. Under hydrostatic compression, this transition occurs at $\sim$ 10.4 GPa, whereas under  the HP-LPD conditions achieved using RDAC,  the PT initiates at only $\sim$ 3.1 GPa, corresponding to a reduction of nearly 70\% in the transition pressure. Phase fraction analysis reveals that plastic deformation promotes earlier nucleation and gradual growth of the $\beta-Sn$ phase over a broader pressure range. Radial mapping shows that both pressure and $\beta-Sn$ phase fraction are highest at the sample center and decrease toward the edges. The PT initiation pressure is nearly same at center. The deviatoric stress estimates from XRD data reaches a saturated value, confirming achievement of plastic deformation region before PT initiation. Under HP-LPD conditions the evolution of $\beta-Sn$ phase fraction can be described by an accumulated plastic strain controlled kinetics. Our Raman measurements which is a more sensitive technique for local stresses, suggest nearly three times higher grain level deviatoric stress which saturates at very low macro-pressures, again confirming state of plastic deformation. The grain level deviatoric stress values are very close to the theoretically limiting values for the phase stability of diamond phase. Our EXAFS measurements also corroborate these observations with maximum contributions coming from defects, reaching nearly limiting values of deviatoric stresses. Both Raman and EXAFS measurements confirm presence of stress concentrators with limiting deviatoric stress values which might be  continuously populating with accumulated plastic strain. As soon as these highly stressed regions transform, the local stresses significantly reduce. The PT completion pressure is nearly same for both HHP and HP-LPD conditions. Our OR analysis using ODF of both the phases suggest $\Sigma3$-twin-accommodated Bain reference OR, earlier suggested for Si \cite{Chen2022}.

\end{document}